\documentclass[a4paper,11pt]{article}
\usepackage{graphicx} % Required for inserting images
\usepackage{amsmath}
\usepackage{amssymb}
\usepackage{amsfonts}
\usepackage{geometry}
\usepackage{microtype}
\usepackage{babel}
\usepackage{amsthm}
\usepackage[hypertexnames=false]{hyperref}
\usepackage{comment}
\usepackage[utf8]{inputenc}
\usepackage{xcolor}

\hypersetup{
    colorlinks=true,   	% false: boxed links; true: colored links
    linkcolor=red,      % color of internal links (change box color 
    citecolor = [rgb]{0 0.7 0},   	% color of links to bibliography
    filecolor=magenta, 	% color of file links
    urlcolor=blue
}

\newcommand{\RL}{{\mathbb R}}

\newcommand{\IN}{{\mathbb Z}}

\newcommand{\BBP}{{\mathbb P}}

\newcommand{\COV}{\mbox{\rm Cov}}

\def\ba{\begin{align}}
\def\ea{\end{align}}
\def\ban{\begin{align*}}
\def\ean{\end{align*}}

\def\be{\begin{eqnarray}}
\def\ee{\end{eqnarray}}
\def\ben{\begin{eqnarray*}}
\def\een{\end{eqnarray*}}

\def\bqq{\begin{equation}}
\def\eqq{\end{equation}}
\def\bqqn{\begin{equation*}}
\def\eqqn{\end{equation*}}

\def\sq{$\Box$}

\def\qed{\ifmmode\sq\else{\unskip\nobreak\hfil
\penalty50\hskip1em\null\nobreak\hfil\sq
\parfillskip=0pt\finalhyphendemerits=0\endgraf}\fi\par\medbreak}

\newsavebox{\junk}
\savebox{\junk}[1.6mm]{\hbox{$|\!|\!|$}}

\def\det{{\mathop{\rm det}}}

\def\til={{\widetilde =}}

\def\clA{{\cal A}}

\def\clC{{\cal C}}

 \def\eq#1/{(\ref{#1})}

\newtheorem{theorem}{Theorem}[section]

\newtheorem{proposition}[theorem]{Proposition}
\newtheorem{lemma}[theorem]{Lemma}
\newtheorem{definition}[theorem]{Definition}
\newtheorem{example}[theorem]{Example}

\def\eq#1/{(\ref{e:#1})}

\def\bdes{\begin{description}}
\def\edes{\end{description}}

\def\notes#1{}

\definecolor{mag}{rgb}{0.7,0,0.3}
\definecolor{dgreen}{rgb}{0.1,0.5,0.1}
\definecolor{dred}{rgb}{.8,0,0}
\definecolor{gray}{rgb}{.8,.8,.8}
\definecolor{brown}{rgb}{0.6451,0.3706,0.1745}

\newif\ifmarkrevisions
\markrevisionsfalse
\newcommand{\revisioncolor}{\ifmarkrevisions\color{blue}%
  \hypersetup{linkcolor=blue,citecolor=blue,urlcolor=blue}\fi}
\DeclareRobustCommand{\rev}[1]{{\revisioncolor#1}}

\newcommand{\R}{\mathbb{R}}

\newcommand{\E}{\mathbb E}

\title{Quantitative stability for Tao's entropy power inequality 
in ${\mathbb Z}^d$}

\author{%
Norman El Fartass\thanks{%
D\'{e}partement de Math\'{e}matiques,
\'{E}cole Normale Sup\'{e}rieure Paris-Saclay,
91190 Gif-sur-Yvette, France.
Email:
\texttt{norman.el\_fartass@ens-paris-saclay.fr}.
}
\and 
Lampros Gavalakis\thanks{%
Statistical Laboratory, Centre for Mathematical Sciences, 
University of Cambridge, Wilberforce Road, Cambridge CB3 0WB, U.K.
Email: 
\texttt{lg560@cam.ac.uk}.
}
\and 
Ioannis Kontoyiannis\thanks{%
Statistical Laboratory, Centre for Mathematical Sciences, 
University of Cambridge, Wilberforce Road, Cambridge CB3 0WB, U.K.
Email: 
\texttt{yiannis@maths.cam.ac.uk}.
}
}
\date{\today}

\begin{document}

\maketitle

\begin{abstract}
Tao (CPC, 2010) established a discrete version of
Shannon's classical entropy power inequality
stating that,
if $X,X'$ are independent
and identically distributed random variables
with values in a torsion-free abelian group,
then $H(X+X')\geq H(X)+\frac{1}{2}\log 2+o(1)$,
as $H(X)\to\infty$, where $H(X)$ is the 
Shannon entropy of $X$.
Over the past two years, there have been many
developments extending, sharpening and generalizing
Tao's result. In the case of independent random vectors in $\IN^d$ satisfying 
lattice regularity conditions no stronger than log-concavity, 
we establish a generalized entropy power inequality for subset sums.
Then we prove a new quantitative stability estimate
for the asymptotic bound
$H(X+Y)\geq\frac{1}{2}H(X)+\frac{1}{2}H(Y)
+\frac{d}{2}\log 2+o(1)$, when $X,Y$ are independent random vectors in $\IN^d$ with
almost isotropic log-concave extensions.
Unlike earlier results that relied on bounds
on the Poincar\'{e} constants of \rev{the summands after uniform smoothing,} 
the proof of our stability bound
employs a different approach, based on
approximating the entropy of the discrete sum $X + Y$ 
by the differential entropy of the sum of the
continuous almost isotropic extensions of $X$ and $Y$.
\end{abstract}

\section{Introduction and main results}
%%%%%%%%%%%%%%%%%%%%%%%%%%%%%%%%%%%%%%%%%%%%%%%%%%%%%%%%%%%%%%%%

\subsection{Shannon's entropy power inequality}
%%%%%%%%%%%%%%%%%%%%%%%%%%%%%%%%%%%%%%%%%%%%%%%%%%%%%%%%%%%%%%%%

One of the several equivalent formulations of Shannon's
entropy power inequality (EPI)~\cite{shannon:48,stam:59,dembo-cover-thomas:91}
states 
that,
for any pair of independent random vectors $X, Y$ in $\mathbb{R}^d$
and any $\lambda\in(0,1)$,
\begin{align}
h(\sqrt{\lambda}X + \sqrt{1-\lambda}Y) 
\geq \lambda h(X) + (1-\lambda)h(Y)\rev{,}
\label{eq:EPI}
\end{align}
where $h(X)$ denotes the (differential) entropy 
of a random vector $X$, defined as,
$$
h(X) = -\int f \log f,
$$
whenever the law of $X$ has a density $f$ with
respect to Lebesgue measure on $\RL^d$ and the integral
exists, and as $h(X)=-\infty$ otherwise.
In the nontrivial case where
the entropies in~\eqref{eq:EPI} are finite,
equality holds 
if and only if $X$ and~$Y$ are Gaussian
with the same covariance~\rev{\cite[Theorem~1.3]{gavalakis-norman:arxiv1}}.

A number of qualitative stability 
results have been 
established for the EPI, giving conditions under which
near-equality in~\eqref{eq:EPI}
implies that the laws of $X,Y$ are necessarily
appropriately close to Gaussians with the 
same covariance; see, e.g., the notable 
works by Carlen and Soffer~\cite{carlen:91}
and by Courtade, Fathi and Pananjady~\cite{courtade:18},
and the more recent work~\cite{gavalakis-norman:arxiv1}.

More attention has been devoted to obtaining
{\em quantitative} stability bounds. For independent 
random vectors $X,Y$ 
let $\delta_{\rm EPI}(X,Y)$ denote 
the EPI ``deficit'' in the case $\lambda=1/2$,
$$
\delta_{\mathrm{EPI}}(X,Y)
:= h\left(\sqrt{\frac{1}{2}}X + \sqrt{\frac{1}{2}}Y\right) 
- \frac{1}{2} h(X) - 
\frac{1}{2}h(Y).
$$
Ball, Barthe and Naor~\cite{ball:03} showed 
that,
if $X$ is an $\RL$-valued random variable
with \rev{a density, finite differential entropy, positive finite variance $\sigma^2$, and }a finite Poincar\'{e} constant $C_P(X)$,
then
$$D(X\|Z) \leq \Big(\frac{ 2C_P (X) + 2\sigma^2}{\sigma^2}\Big)
\delta_{\rm EPI}(X,X'),$$
where $X'$ is an independent copy of $X$,
$Z$ is a Gaussian with the same \rev{mean and }variance $\sigma^2$ as $X$,
and $D(\cdot\|\cdot)$ denotes the relative entropy.
This was generalized to higher dimensions 
by Ball and Nguyen~\cite{ball:12} who  
identified {\em log-concavity} as a key
sufficient condition.

Related bounds are established
in~\cite{KM:14,KM:16,eldan:20}, 
further connections between
$\delta_{\rm EPI}(X,X')$
and the closely related 
``entropic doubling constant''
are discussed 
in~\cite{gavalakis-doubling:24,gavalakis-rupert:26},
and extensions to random variables in general
compact groups are developed in~\cite{GKSW:arxiv26};
see~\cite{EPI:26toappear} 
for a more detailed discussion of the relevant literature.

\subsection{Tao's discrete EPI}
%%%%%%%%%%%%%%%%%%%%%%%%%%%%%%%%%%%%%%%%%%%%%%%%%%%%%%%%%%%%%%%%

Taking $\lambda=1/2$ and $X,X'$ independent and identically distributed 
(i.i.d.)
in \rev{the one-dimensional case of Shannon's EPI}~\eqref{eq:EPI} \rev{gives}
$$h(X+X')\geq h(X)+\frac{1}{2}\log 2.$$
Partly thus motivated, 
Tao~\cite{tao:10} established the following
discrete EPI-like statement: For any 
pair of i.i.d.\ discrete random variables 
$X,X'$ in a torsion-free abelian group,
\bqq
H(X+X') \geq H(X) + \frac12\log{2} - o(1),
\label{eq:TEPI}
\eqq
as $H(X) \to \infty$. Here, $H(X)$ denotes
the (Shannon) entropy of a discrete random
variable taking values in a set $A$,
$$H(X):=-\sum_{x\in A}\BBP(X=x)\log\BBP(X=x).$$

A careful examination of the
proof of~\eqref{eq:TEPI} 
in~\cite{tao:10} leads 
to an extremely slow rate for the $o(1)$ 
term converging to 
zero~\cite{gavalakis:thesis}.
Also, as as already in~\cite{tao:10},
the class of (asymptotic) extremizers
in~\eqref{eq:TEPI} is very broad. 
However, 
much more can be said
under additional assumptions.

Assuming $X$ has a discrete 
log-concave distribution on $\IN$,
it is possible to derive~\cite{gavalakis:24}
a much sharper, explicit rate for~\eqref{eq:TEPI},
\rev{and to show that near-extremizers are close to discretized Gaussians.} % ~\cite{EPI:26toappear}. 
In fact,
the following stability bound is proved
in~\cite{EPI:26toappear}.
There are absolute constants $C_1,C_2$ such that,
for any discrete log-concave random variable $X$
on $\IN$ with (necessarily finite) 
variance $\sigma^2$,
\bqq
D(X\|Z^{(\IN)})\leq C_1\Big[H(X+X')-H(X)-\frac{1}{2}\log 2\Big]
+C_2\frac{\log\sigma}{\sigma},
\label{eq:1dstability}
\eqq
for all $\sigma$ large enough,
where $D(\cdot\|\cdot)$ again denotes the
relative entropy,
and
$Z^{(\IN)}$ is a
Gaussian with the same mean and variance as $X$, discretized 
on $\IN$. Since $H(X)\to\infty$ always implies $\sigma^2\to\infty$,
this is a genuine stability bound for~\eqref{eq:TEPI}.

More recently, two further generalizations were developed.
First,~\eqref{eq:TEPI}
was extended
to the case of independent
but not necessarily identically distributed random variables
$X,Y$, with values in any torsion-free abelian group. In that case,
it was shown~\cite{wang:26} that,
\bqq
H(X+Y)\geq\frac{1}{2}H(X)+\frac{1}{2}H(Y)+\frac{1}{2}\log 2 - o(1),
\label{eq:nonTEPI}
\eqq
as $\max\{H(X),H(Y)\}\to\infty$, and an explicit rate
for the $o(1)$ term was also provided.
This result was originally conjectured in~\cite{gavalakis-goh:arxiv},
and can be viewed as a discrete torsion-free analog
of Shannon's EPI~\eqref{eq:EPI} with \rev{$d=1$ and }$\lambda=1/2$:
$$h(X+Y)\geq\frac{1}{2}h(X)+\frac{1}{2}h(Y)+\frac{1}{2}\log 2.$$

In a different direction,
the following extension of~\eqref{eq:TEPI} 
to any finite number $n\geq 2$ of i.i.d.\ random variables
$X_1,\ldots,X_n$
was conjectured by Tao in~\cite{tao:10}:
\bqq
H(X_1+\cdots+X_{n})\geq H(X_1+\cdots+X_{n-1})+\frac{1}{2}
\log\Big(\frac{n}{n-1}\Big) - o(1),
\label{eq:nTEPI}
\eqq
as $H(X_1) \to \infty$.
This was
first proved under log-concavity in $\IN$~\cite{gavalakis:24}
and in $\IN^d$ \rev{under an almost isotropic log-concave extension hypothesis}~\cite{fradelizi:26}, 
where quantitative bounds were also obtained,
and 
it was established 
in the general case
of torsion-free abelian groups 
in~\cite{liu:26}.
% \rev{The finite-support statements in~\cite{tao:10,liu:26}
% extend to finite-entropy summands by truncation.}
As with the earlier results~\eqref{eq:TEPI} 
and~\eqref{eq:nonTEPI}, the more general bound
in~\eqref{eq:nTEPI} was partly motivated
by a corresponding continuous generalization
of the EPI~\cite{artstein:04},
stating that the entropy of the standardized sums 
of i.i.d.\ random vectors
$X_1,\ldots,X_{n}$ in $\RL^d$, 
increases with $n$:
$$h\left(\frac{1}{\sqrt{n}}\sum_{i=1}^{n}X_i\right)
\geq h\left(\frac{1}{\sqrt{n-1}}\sum_{i=1}^{n-1}X_i\right).$$

\subsection{Outline of main results}
%%%%%%%%%%%%%%%%%%%%%%%%%%%%%%%%%%%%%%%%%%%%%%%%%%%%%%%%%%%%%%%%

The main goal of this work is to derive
more general and finer versions of the
discrete EPI results in~\eqref{eq:TEPI},~\eqref{eq:nonTEPI}
and~\eqref{eq:nTEPI}, and of the stability
bound~\eqref{eq:1dstability},
in the case of discrete log-concave 
random vectors in $\IN^d$.

Our first main result,
Theorem~\ref{EPIdIndepTh}, establishes
an inequality
that extends the original 
discrete EPI~\eqref{eq:TEPI} 
and its generalizations in~\eqref{eq:nonTEPI} 
and~\eqref{eq:nTEPI}, 
to the case of any finite number $n\geq 2$
of independent and not necessarily 
identically distributed random vectors 
$X_1,\ldots,X_n$ in $\IN^d$.
Assuming that the laws of the
$\{X_i\}$ 
\rev{belong to the fixed regularity class of Section~\ref{s:prelim}}
and that they admit almost isotropic extensions 
\rev{(see Section~\ref{s:isotropic})}, 
Theorem~\ref{EPIdIndepTh} shows that,
for fixed $n, d$ and for any nonempty collection $\clC$ 
of \rev{nonempty }subsets of $\{1,\ldots,n\}$, we have,
\begin{equation}
H\left(\sum_{i=1}^n X_i\right)
\;\geq\;
\frac1{|\mathcal{C}|}
\sum_{A\in\mathcal{C}}H\left(\sum_{i\in A}X_i\right)
+\frac{d}{2}\log\frac{|\mathcal{C}|}{r}
-o(1),
\label{eq:discreteMB}
\end{equation}
as $\max\{H(X_1),\ldots,H(X_n)\}\to\infty$, 
where 
$r$ is the maximum number of sets 
in $\mathcal{C}$ in which any index 
$1\leq i\leq n$ appears. 

Taking $X_1,\ldots,X_n$
to be i.i.d.\  and
$\clC$ to be the collection
of subsets of $\{1,\ldots,n\}$ of size 
$n-1$, \eqref{eq:discreteMB}~gives 
a stronger, dimensional version of~\eqref{eq:nTEPI}
in $\IN^d$.
Similarly, taking $n=2$ and
$\clC=\{\{1\},\{2\}\}$,~\eqref{eq:discreteMB}~yields 
a strengthening of~\eqref{eq:nonTEPI}.
Moreover, Theorem~\ref{EPIdIndepTh}
provides a rate of convergence
for the $o(1)$ term in~\eqref{eq:discreteMB}.
It shows that it is 
$O_{n,d}(\frac{\log\sigma}{\sigma})$, where
$\sigma := [\det (\mathrm{Cov}(\sum_{i=1}^nX_i))]^{\frac{1}{2d}}
\to \infty$ as $\max\{H(X_1),\ldots,H(X_n)\}\to\infty$,
and where, \rev{for the fixed class, }the implicit constant in the rate depends only on $n$ and $d$.

As with all previous generalizations 
described above, the new
inequality is motivated by a corresponding
continuous generalization of Shannon's EPI,
due to Madiman and Barron.
Indeed, the proof of Theorem~\ref{EPIdIndepTh} is 
a combination of the continuous generalized EPI 
in~\cite{madiman:07} 
with a result on approximating the discrete 
entropy of \rev{sums of independent lattice random vectors}
by an appropriate differential entropy 
(Theorem~\ref{thm:approximate}).

Our second main result 
is a generalization
of the discrete stability estimate~\eqref{eq:1dstability}
in~\cite{EPI:26toappear,gavalakis-stability:ISIT26},
to non-i.i.d.\ log-concave random vectors 
in any dimension: 

\begin{theorem}[EPI stability in $\IN^d$]
\label{discreteStabilityThIntro}
Let $X,Y$ be independent, centered, random 
vectors in $\mathbb Z^d$, with log-concave,
almost isotropic extensions,
and let
$\sigma^{2d}:=\min\{\det(\operatorname{Cov}(X)),
\det(\operatorname{Cov}(Y))\}.$
If there are constants $C_1,C_2$ such that 
$$0<C_1 \leq \Big[\frac{\det(\operatorname{Cov}(X))}
{\det(\operatorname{Cov}(Y))}\Big]^{\frac{1}{2d}} \leq C_2<\infty,$$ 
then there is a constant $C=C(C_1,C_2)$,
independent of the dimension $d$,
such that, 
as $\sigma\to\infty$, 
$$
D\left(X\middle\|Z^{(\mathbb Z^d)}\right)
+
D\left(Y\middle\|Z^{(\mathbb Z^d)}\right)
 \leq
C\!
\left[H(X+Y)-\frac12H(X)-\frac12H(Y)-\frac d2\log 2
\right]\!+O_{d,C_1,C_2}\Big(\frac{\log \sigma}{\sigma}\Big),
$$
where 
$Z^{(\mathbb Z^d)}$ denotes a centered Gaussian random vector
with covariance
$\frac12\left(\operatorname{Cov}(X)+\operatorname{Cov}(Y)\right)$,
discretized on $\mathbb Z^d$,
and where the implicit constant in the rate depends on~$d,C_1,C_2$.
\end{theorem}

For a Gaussian random vector $Z\sim \mathcal{N}(\mu,K)$ in $\rev{\RL^d}$
with density $\phi_{\mu,K}$, the
discretized Gaussian $Z^{(\IN^d)}$ is the discrete random vector
with 
$$\BBP\big(Z^{(\IN^d)}=k\big)=\int_{k+[0,1)^d}\phi_{\mu,K}(x)\,dx,
\quad k\in \IN^d.$$

Theorem~\ref{discreteStabilityThIntro} is an immediate
corollary of the 
slightly more general result in
Theorem~\ref{discreteStabilityTh}. 
This can also be seen as a discrete analogue 
of~\cite[Theorem~2]{eldan:20}, which is used
in the proof. 

The proof 
of Theorem~\ref{discreteStabilityTh}
\rev{differs substantially from the proofs of the corresponding}
one-dimensional results for i.i.d.\ $X,Y$ 
in~\cite{EPI:26toappear,gavalakis-stability:ISIT26}
and for general independent $X,Y$ in Section~\ref{Zsubsec}.
Those results depend on~\cite[Proposition~12]{EPI:26toappear},
which gives 
a finite upper bound for the Poincar{\'e} constant of $X+U$, 
when $X$ is log-concave on $\mathbb{Z}$ and $U$ is an 
independent continuous uniform. 
As we show in Example~\ref{counterexample},
the Poincar{\'e} constant of $X+U$ may be infinite
in dimension~3.
Therefore, we employ a different approach 
based on approximating the 
entropy of the discrete sum $X+Y$ by the differential
entropy $h(\tilde{X}+\tilde{Y})$ of the sum of their 
continuous almost isotropic extensions $\tilde{X},\tilde{Y}$,
and on the recently proved KLS inequality~\cite{KLS1,KLS2,KLS3}.

\subsection{Log-concavity and almost isotropicity}
%%%%%%%%%%%%%%%%%%%%%%%%%%%%%%%%%%%%%%%%%%%%%%%%%%%%%%%%%%%%%%%%
\label{s:isotropic}

In one dimension, there is a single clear definition of 
log-concavity: A random variable $X$ in~$\IN$, 
or its associated
probability mass function (p.m.f.) $p$ on $\IN$,
\rev{is called} discrete log-concave if and only if 
$\{k\in\IN:p(k)>0\}$ is an integer interval and
$p(k)^2 \geq p(k - 1)p(k + 1)$, for all $k\in\IN$.
[Throughout, log denotes the natural logarithm.]
But in higher dimensions, there are various different 
generalizations.
Following~\cite{fradelizi:26}, we adopt a general 
definition that implies several other notions of log-concavity, 
namely, the one based on extensible log-concave functions;
see~\cite{murota:book} for an extensive discussion.
We call a function $f:\RL^d\to[0,\infty)$ an
{\em extension} of a p.m.f.\ $p$ on $\IN^d$ if $p$
and $f$ agree on $\IN^d$.
We say that a random vector $X$ in $\IN^d$, or its 
associated p.m.f.\ $p$
on $\IN^d$, \rev{is} {\em log-concave} if and only if 
$p$ has \rev{an }integrable log-concave extension.

Another important condition we use in our results is 
almost isotropicity. For an integrable function
$f:\RL^d\to[0,\infty)$ \rev{with $\int f>0$}, we can define a density
$\tilde{f}$  by normalization
$\tilde{f}:=f/\int_{\RL^d} f$. \rev{If $\tilde f$ has finite second moments, we define}
the {\em covariance} of $f$, $\COV(f)$, as the covariance
matrix of a random vector $\tilde{X}$ with density $\tilde{f}$.
The function $f$ is {\em isotropic} if its covariance
is $\COV(f)=\sigma^2 I_d$, for some \rev{$\sigma^2>0$.}

Since our results are asymptotic, we are interested
in collections of nonnegative integrable 
functions $(f_\sigma)_{\sigma>0}$. We say
that the family $(f_\sigma)$ is {\em almost isotropic}
if, \rev{as }$\sigma\to\infty$,
$$[\COV(f_{\sigma})]_{ij}=\begin{cases}
\sigma^2+O(\sigma),&\;\mbox{for}\;i=j,\\
O(\sigma),&\;\mbox{for}\;i\neq j.
\end{cases}
$$
Similarly, we say that a family of random vectors $(X_\sigma)$,
or their associated p.m.f.s $(p_\sigma)$, are almost isotropic,
if their corresponding extensions $(f_\sigma)$ are almost
isotropic. In fact, whenever we assume that a random vector
is log-concave with an almost isotropic extension, we always
implicitly assume that it is the log-concave extension of $X$
that is almost isotropic.

The terminology ``almost isotropic'' 
comes from the easy to verify fact that
$(f_\sigma)$ is almost isotropic if and only if
$$\|\COV(f_\sigma) - \sigma^2 I_d\|_{\rm op} = O(\sigma),$$
as $\sigma\to\infty$, 
where $\|A\|_{\rm op}$ denotes the operator norm
of a matrix $A$.

Our main results 
-- the generalized EPI in Theorem~\ref{EPIdIndepTh}
and the EPI stability bound in Theorem~\ref{discreteStabilityTh} --
are both asymptotic statements about sequences 
of random vectors in $\IN^d$ \rev{in the high-entropy regime.} 
\rev{For a summand $X_i$ in the fixed regularity class with determinant scale
$\sigma_i=[\det(\COV(X_i))]^{1/(2d)}$, condition~$(i)$ in
Section~\ref{s:prelim} gives $H(X_i)\ge d\log\sigma_i-\log c_1$.
For an independent uniform $U$ on $(0,1)^d$, the Gaussian
entropy bound and Lemma~\ref{lem:sigma_a_bound} give
$H(X_i)=h(X_i+U)\le\tfrac d2\log(2\pi e[A(c_2,d)\sigma_i^2+1/12])$.
Thus, for fixed $n,d$, Lemma~\ref{lem:a_estimate} implies that} $\max\{H(X_1),\ldots,H(X_n)\}\to\infty$
is in fact equivalent to $\det(\COV(\sum_{i=1}^nX_i))\to\infty$;
see also~\cite[Remark~6]{fradelizi:26}.
\rev{When we say that} ``$f$ is almost isotropic''
or that ``$X$ admits an almost isotropic extension $f$''
we mean that $f$ represents a family of functions 
$(f_\sigma)_{\sigma>0}$ indexed
by the underlying parameter
$\sigma := [\det(\COV(f))]^{\rev{1/(2d)}}$,
which tends to infinity.

\section{Generalized EPI and stability in \texorpdfstring{$\IN$}{}}
%%%%%%%%%%%%%%%%%%%%%%%%%%%%%%%%%%%%%%%%%%%%%%%%%%%%%%%%%%%%%%%%
\label{Zsubsec}

In this section we
first establish the results described in the Introduction
in the special case of random variables in $\IN$. This helps
clarify proof ideas and allows us to derive more
explicit bounds than in the general case of random vectors
in $\IN^d$.

First, we observe that the proof of~\cite[Theorem~1]{gavalakis:24} 
immediately extends to give the following 
seemingly more general approximation for the
entropy of discrete log-concave random variables.

\begin{theorem}[Entropy approximation in $\IN$]
\label{thm:discrete_estimate}
Let $S$ be a log-concave discrete random 
variable on $\mathbb{Z}$ with variance $\sigma_S^2$, 
and let $U^{(m)} := \sum_{i=1}^{m} U_i$ where $U_1,\ldots,U_m$ are i.i.d.\ 
uniforms on $(0,1)$ independent of $S$, for some fixed $m\geq 1$. 
Then, as $\sigma_S\to\infty$,
\[
h\bigl(S+U^{(m)}\bigr) = H(S) + o(1).
\]
In fact, the following
explicit bound holds,
\begin{equation}
\big| h(S+U^{(m)}) - H(S) \big|
\leq \varepsilon_m(\sigma_S)
:= 2^{m+6}\, e^{-\sigma_S^{1/5}} \sigma_S^{3}
+ \frac{2^{m+2}}{\sigma_S}\log\bigl(2^{m+2}\sigma_S\bigr)
+ \frac{\log \sigma_S^{2}}{8\sigma_S^{2}},
\label{eq:borne_explicite}
\end{equation}
as long as,
$$\sigma_S \;\geq\; \max\Bigl\{\, 2^{m+2},\; (12e^3)^{5/3} \,\Bigr\}.
% \label{eq:condition_sigma}
$$
\end{theorem}

We remark that~\cite[Theorem~1]{gavalakis:24} is claimed to hold 
for $\sigma > \max{\{2^{m+2}/\sqrt{m},3^7/\sqrt{m}\}}$, but the application 
of~\cite[Lemma~9]{gavalakis:24} in~\cite[Eq.~(46)]{gavalakis:24} requires 
the stronger assumption $\sigma > (12e^3)^{5/3}/\sqrt{m}$. In any case, 
we believe that the absolute constants in these estimates can 
be significantly improved.

We can now establish the generalized EPI~\eqref{eq:discreteMB}
in the special case of $\IN$, with an explicit convergence rate.

\begin{theorem}[Generalized EPI in $\IN$]
\label{noniidoned}
Let 
$X_1, \dots, X_n$ be independent (not necessarily identically
distributed) log-concave random variables on $\mathbb{Z}$ with
variances $\sigma_1^2, \dots, \sigma_n^2$, for some
fixed $n\geq 2$. Set
$\sigma_{S_n}^2 := \sum_{i=1}^n \sigma_i^2$,
let
$\mathcal{C}$ be a nonempty collection of nonempty subsets of
$\{1,\dots,n\}$, and let
\[
r := \max_{1\leq i\leq n}
\bigl|\{A\in\mathcal{C}:i\in A\}\bigr|.
\]
Then, as $\sigma_{S_n}\to\infty$,
\begin{equation} 
\label{expformEPI}
H\left(\sum_{i=1}^n X_i\right)
\geq
\frac12\log\left(
\frac1r\sum_{A\in\mathcal{C}}
\exp\left\{2H\left(\sum_{i\in A}X_i\right)\right\}
\right)-o(1).
\end{equation}
In fact, the following explicit bound holds,
\begin{equation} \label{logformEPI}
H\left(\sum_i X_i\right)
\geq
\frac1{|\mathcal{C}|}
\sum_{A\in\mathcal{C}}H\left(\sum_{i\in A}X_i\right)
+\frac12\log\frac{|\mathcal{C}|}{r}
-\varepsilon_n(\sigma_{S_n}),
\end{equation}
where $\varepsilon_n$ is defined in~\eqref{eq:borne_explicite},
as long as,
\[
\sigma_{S_n}\geq
\max\bigl\{2^{n+2},\,(12e^3)^{5/3}\bigr\}.
\]
\end{theorem}

\begin{proof}
Let $U_1,\dots,U_n$ be i.i.d.\ uniforms on $(0,1)$, independent
of $X_1,\ldots,X_n$. We write
$N(X)=\frac1{2\pi e}e^{2h(X)}$ for the entropy power
of a random variable $X$.

By the generalized EPI of~\cite[Theorem~3]{madiman:07},
\[
N\left(\sum_{i=1}^n(X_i+U_i)\right)
\geq \frac1r\sum_{A\in\mathcal{C}}
N\left(\sum_{i\in A}(X_i+U_i)\right),
\]
and, taking logarithms,
\begin{equation}
h\left(\sum_{i=1}^n(X_i+U_i)\right)
\geq
\frac12\log\left(
\frac1r\sum_{A\in\mathcal{C}}
\exp\left\{2h\left(\sum_{i\in A}(X_i+U_i)\right)\right\}
\right).
\label{eq:entropy_inequality}
\end{equation}
Then,
using independence and the fact that
conditioning reduces entropy,
for \rev{each $A\in\mathcal C$ and any $j\in A$} we have,
\begin{align*}
h\Bigl(\sum_{i\in A}(X_i+U_i)\Bigr)
&\geq
h\Bigl(\sum_{i\in A}(X_i+U_i)
       \,\Big|\, (U_i)_{i\in A\setminus\{j\}}\Bigr)\\
&=
h\Bigl(\sum_{i\in A}X_i+U_j\Bigr)\\
&=
H\Bigl(\sum_{i\in A}X_i\Bigr),
\end{align*}
where the last equality is because
$h(Y+U_j)=H(Y)$ for any integer-valued random variable $Y$ \rev{independent of $U_j$}.
Consequently,~\eqref{eq:entropy_inequality} yields
\[
h\Bigl(\sum_{i=1}^n(X_i+U_i)\Bigr)
\geq
\frac12\log\left(
\frac1r\sum_{A\in\mathcal{C}}
\exp\left\{2H\Bigl(\sum_{i\in A}X_i\Bigr)\right\}
\right).
\]

Now, let $S_n:=\sum_{i=1}^nX_i$ and $U^{(n)}:=\sum_{i=1}^nU_i$.
Then the sum $S_n$ is log-concave
on $\mathbb{Z}$~\cite{hoggar:74,bobkov:22b} with 
variance $\sigma_{S_n}^2$, and
applying Theorem~\ref{thm:discrete_estimate} to $S_n$ with $m=n$ gives
\[
h\Bigl(\sum_{i=1}^n(X_i+U_i)\Bigr)
=h(S_n+U^{(n)})
\leq H(S_n)+\varepsilon_n(\sigma_{S_n}).
\]
Combining the preceding two inequalities 
proves~\eqref{expformEPI},
since $\varepsilon_n(\sigma_{S_n})\to0$ as $\sigma_{S_n}\to\infty$. 

Finally, the convexity of the exponential gives
\[
\frac1r\sum_{A\in\mathcal{C}}
\exp\left\{2H\Bigl(\sum_{i\in A}X_i\Bigr)\right\}
\geq
\frac{|\mathcal{C}|}{r}
\exp\left\{
\frac2{|\mathcal{C}|}
\sum_{A\in\mathcal{C}}H\Bigl(\sum_{i\in A}X_i\Bigr)
\right\},
\]
which establishes~\eqref{logformEPI}
and completes the proof.
\end{proof}

In the recent preprint~\cite{yaoyuan:24} it was noted that the 
entropic doubling 
argument of Johnson and Barron~\cite{johnson-barron:04} extends 
to non-i.i.d.\ random 
variables. Using this observation, we extend the stability estimate 
of~\cite{EPI:26toappear} to the non-i.i.d.\ case.  

Recall that the relative entropy $D(\mu\|\nu)$ between
two probability measures on the same measurable space $(A,\clA)$
is defined as 
$$D(\mu\|\nu)=\int\log\frac{d\mu}{d\nu}\,d\mu,$$
whenever $\mu\ll\nu$ and as 
$D(\mu\|\nu)=+\infty$ otherwise.
For two random variables $X,Y$ with laws $\mu,\nu$ on
the \rev{same measurable space}, we write $D(X\|Y)$
for $D(\mu\|\nu)$, and for a random vector $X$ in
$\RL^d$ we write $D(X)$ for the relative entropy
$D(X\|Z)$ between $X$ and a Gaussian $Z$ with the
same mean and covariance as $X$.

\begin{theorem}[EPI stability in $\IN$]
Let $X_1, X_2$ be independent log-concave 
random variables in $\mathbb{Z}$, 
with 
means $\mu_1,\mu_2$ and variances $\sigma_1^2,\sigma_2^2$,
respectively. For $i=1,2$, let $Z_i^{(\mathbb{Z})}$ be a Gaussian 
with mean $\mu_i$ and variance $\sigma_i^2$, discretized on $\mathbb{Z}$.

There are absolute constants $C_1,C_2$ and $N$, such that,
as long as $\sigma_1^2,\sigma_2^2\geq N$, we have:
\begin{align}
\frac{1}{2}\big[
D(X_1\Vert Z_1^{(\mathbb Z)})+D(X_2\Vert Z_2^{(\mathbb Z)})
\big]
&\le C_1\Bigl[H(X_1+X_2)-\frac12H(X_1)-\frac12H(X_2)-\frac12\log{2}\Bigr] 
	\nonumber\\ 
& \quad +C_2\frac{\log\min\{\sigma_{1},\sigma_2\}}
	{\min\{\sigma_{1},\sigma_2\}}-\frac12\log
	\frac{\sigma_1^2+\sigma_2^2}{2\,\sigma_1\sigma_2}.
	\label{eq:1dstable}
\end{align}
\end{theorem}

\begin{proof}
Assume without loss of generality that $\sigma_1\le\sigma_2$. 
Let $U_1,U_2$ be two i.i.d.\ continuous random variables uniformly 
distributed on $(0,1)$, independent of $(X_1,X_2)$,
so that each $X_i+U_i$ 
has
$
  \operatorname{Var}(X_i+U_i)=\sigma_i^2+\frac{1}{12}.
$
Also let
  $s^2:=\frac{1}{2}\left(\sigma_1^2+\sigma_2^2+\frac{1}{6}\right) $ and
  $$
  V_i:=\frac{X_i+U_i}{s}, \quad i=1,2,
  $$
so that $\frac{1}{2}(\operatorname{Var}(V_1)+\operatorname{Var}(V_2))=1$.

We first bound the Poincar\'{e} constants of $X_i+U_i$.
By~\cite[Proposition~12]{EPI:26toappear}\rev{, taking $N\ge4$,}
we have 
\[
  C_P(X_i+U_i)\le 438244\left(\sigma_i^2+\frac{1}{12}\right),
\quad i=1,2.
\]
Using the fact that $C_P(aX)=a^2C_P(X)$, and the elementary bound,
for $i=1,2$,
\[
  \sigma_i^2+\frac{1}{12}
  <\sigma_1^2+\sigma_2^2+\frac{1}{6}=2s^2,
\]
we obtain the absolute bound, for $i=1,2$,
\[
  R^*_{V_i}
  \leq \frac{C_P(X_i+U_i)}{s^2}
  \le 438244\Big(\frac{\sigma_i^2+\frac{1}{12}}{s^2}\Big)
  <R:=876488,
\]
which does not depend on the scale of the $X_i$. 
\rev{Here $R^*_V$ is the Poincar\'e constant restricted to test functions $g$
with $\mathbb E g(V)=\mathbb E g'(V)=0$, so $R^*_V\le C_P(V)$.}

% Moreover, writing
% \[
  % \rho^2:=\frac{\sigma_2^2+1/12}
                       % {\sigma_1^2+1/12}\ge 1,
% \]
% we have
% \[
  % a:=\min\{\operatorname{Var}(V_1), \VAR(V_2)\}
  % =\frac{\sigma_1^2+1/12}{s^2}
  % =\frac{2\left(\sigma_1^2+1/12\right)}
         % {\sigma_1^2+\sigma_2^2+1/6}
  % =\frac{2}{1+\rho^2}\le 1,
% \]
% so that $\min\{a,1\}=a$. Adding $1/12$ to both variances brings 
% their ratio closer to $1$, hence $\rho\le\sigma_2/\sigma_1$, and therefore
% \[
  % a\geq 2\Big[1+\frac{\sigma_2^2}{\sigma_1^2}\Big]^{-1}.
% \]
% Now we can apply
% the continuous stability result
% of~\cite[Theorem~3.4]{yaoyuan:24} to $(V_1,V_2)$,
% specifically, the bound~(2.1) in~\cite{yaoyuan:24},
% to obtain that,
% \begin{equation}
% \label{eq:star}
  % \frac{1}{C_1}
  % \left(\frac{1}{2}\log(2\pi e)-\frac{h(V_1)+h(V_2)}{2}\right)
  % \le\delta_{\mathrm{EPI}}(V_1,V_2),
% \end{equation}
% with $C_1:=1+2R$, as long as $N\geq 4$.

To obtain a bound that is uniform in the two variances, we use 
the normalization
$\tfrac12(\operatorname{Var}(V_1)+\operatorname{Var}(V_2))=1$.
Let $G_1,G_2$ be independent standard Gaussians, independent of
$(V_1,V_2)$, and for $t\geq 0$, let
$$
V_{i,t}:=e^{-t}V_i+\sqrt{1-e^{-2t}}\,G_i,\qquad i=1,2.
$$
Write
$W_t:=\frac{1}{\sqrt{2}}[V_{1,t}+V_{2,t}]$.
Then $\tfrac12(\operatorname{Var}(V_{1,t})
+\operatorname{Var}(V_{2,t}))=1$ for every $t\geq0$.
Moreover, by tensorization of the Poincar\'{e} inequality and the bound
on $C_P(V_i)$ above, for $i=1,2$ we have
\[
R^*_{V_{i,t}}\leq C_P(V_{i,t})
\leq e^{-2t}C_P(V_i)+(1-e^{-2t})C_P(G_i)\leq R.
\]
Writing $J$ for Fisher information and
$\overline J_t:=\tfrac12(J(V_{1,t})+J(V_{2,t}))$, we may therefore
apply~\cite[Proposition~2.2, Eq.~(2.1)]{yaoyuan:24} to obtain, 
for every $t>0$,
\[
\overline J_t-J(W_t)\geq\frac{\overline J_t-1}{1+2R}.
\]
We will integrate this inequality along the Ornstein--Uhlenbeck flow.
By de Bruijn's identity~\cite{EPI:26toappear},
$$\frac{d}{dt}h(V_{i,t})=J(V_{i,t})-1
\quad\mbox{and}\quad
\frac{d}{dt}h(W_t)=J(W_t)-1,$$
since $W_t$ is the
Ornstein--Uhlenbeck evolution of $W_0$. Each entropy converges to its
initial value as $t\downarrow0$ and to $\tfrac12\log(2\pi e)$ as
$t\to\infty$, since the initial variables have finite entropy and
finite second moments. Consequently,
\[
\int_0^\infty \bigl(\overline J_t-J(W_t)\bigr)\,dt
=\delta_{\mathrm{EPI}}(V_1,V_2),
\qquad
\int_0^\infty (\overline J_t-1)\,dt
=\frac12\log(2\pi e)-\frac{h(V_1)+h(V_2)}2.
\]
Thus, taking $C_1:=1+2R$, we obtain
\begin{equation}
\frac{1}{C_1}\left(\frac12\log(2\pi e)
-\frac{h(V_1)+h(V_2)}2\right)
\leq \delta_{\mathrm{EPI}}(V_1,V_2).
\label{eq:star}
\end{equation}

As
\[
  D(X_i+U_i)
  =\frac{1}{2}\log\left(2\pi e\left(\sigma_i^2+\frac{1}{12}\right)\right)
   -h(X_i+U_i),
\]
and $h(V_i)=h(X_i+U_i)-\log s$, we observe that
\begin{align*}
  \frac{1}{2}\log(2\pi e)-\frac{h(V_1)+h(V_2)}{2}
  =\frac{1}{2}\log(2\pi e s^2)
   -\frac{h(X_1+U_1)+h(X_2+U_2)}{2},
\end{align*}
and
\begin{align*}
  \frac{1}{2}\log(2\pi e s^2)
  &=
  \frac{1}{2}\left[
    \frac{1}{2}\log\left(2\pi e\left(\sigma_1^2+\frac{1}{12}\right)\right)
    +\frac{1}{2}\log\left(2\pi e\left(\sigma_2^2+\frac{1}{12}\right)\right)
  \right]\\
  &\quad+\frac{1}{2}\log\left(
    \frac{s^2}
    {\sqrt{\left(\sigma_1^2+\frac{1}{12}\right)
                 \left(\sigma_2^2+\frac{1}{12}\right)}}
  \right).
\end{align*}
Therefore, we have the identity:
$$
  \frac{1}{2}\log(2\pi e)-\frac{h(V_1)+h(V_2)}{2}
  =
  \frac{D(X_1+U_1)+D(X_2+U_2)}{2}+\frac{1}{2}\log\left(
    \frac{s^2}
    {\sqrt{\left(\sigma_1^2+\frac{1}{12}\right)
                 \left(\sigma_2^2+\frac{1}{12}\right)}}
  \right).
$$
Then, using the fact that 
$h(X_i+U_i)=H(X_i)$ and the scale invariance 
of $\delta_{\mathrm{EPI}}$, we deduce that
\begin{align*}
  \delta_{\mathrm{EPI}}(V_1,V_2)
  &=\delta_{\mathrm{EPI}}(X_1+U_1,X_2+U_2)\\
  &=h(S+U^{(2)})-\frac{1}{2}\log 2
    -\frac{H(X_1)+H(X_2)}{2},
\end{align*}
where $S=X_1+X_2$ and $U^{(2)}=U_1+U_2$. Since the random 
variable $S$ is log-concave with variance 
$\sigma_S^2:=\sigma_1^2+\sigma_2^2$, 
Theorem~\ref{thm:discrete_estimate} with \rev{$m=2$ yields}
\[
  h(S+U^{(2)})\le H(S)+\varepsilon_2(\sigma_S).
\]

Writing
\[
  \delta_H(X_1,X_2)
  :=H(X_1+X_2)-\frac{1}{2}H(X_1)-\frac{1}{2}H(X_2)
    -\frac{1}{2}\log 2,
\]
we have
\bqq
  \delta_{\mathrm{EPI}}(V_1,V_2)
  \le\delta_H(X_1,X_2)+\varepsilon_2(\sigma_S).
\label{eq:depis}
\eqq
As the maximal span of each $X_i$ is $1$ by log-concavity, 
using~\cite[Theorem~2.1]{gavalakis:clt} with $n=1$, we get
$$D(X_i\|Z_i^{(\mathbb{Z})})
  \le\frac{1}{2}\log(2\pi e\sigma_i^2)-H(X_i)+\frac{2}{\sigma_i},$$
therefore,
\begin{align}
&\frac{1}{2}\Big[
  D(X_1\|Z_1^{(\mathbb{Z})})+
  D(X_2\|Z_2^{(\mathbb{Z})})
\Big]+\frac{1}{2}\log\frac{\sigma_1^2+\sigma_2^2}{2\sigma_1\sigma_2}
	\nonumber\\
  &\qquad\le
\frac{1}{2}\log\Big(2\pi e\frac{\sigma_1^2+\sigma_2^2}{2}\Big)
-\frac{1}{2}[H(X_1)+H(X_2)]
+\frac{1}{\sigma_1}
+\frac{1}{\sigma_2}
	\nonumber\\
  &\qquad\le\frac{1}{2}\log(2\pi e s^2)
-\frac{1}{2}[H(X_1)+H(X_2)]
+\frac{1}{\sigma_1}
+\frac{1}{\sigma_2}
	\nonumber\\
  &\qquad\leq C_1\delta_{\rm EPI}(V_1,V_2)
	+\frac{2}{\min\{\sigma_1,\sigma_2\}},
	\label{eq:clt}
\end{align}
where the last inequality follows by~\eqref{eq:star}.
Finally, combining~\eqref{eq:clt} 
% with~\eqref{eq:identity} ?????
with~\eqref{eq:depis} \rev{yields}
\begin{align*}
\frac{1}{2}\Big[
  D(X_1\|Z_1^{(\mathbb{Z})})+
  D(X_2\|Z_2^{(\mathbb{Z})})
\Big]+\frac{1}{2}\log\frac{\sigma_1^2+\sigma_2^2}{2\sigma_1\sigma_2}
\leq C_1\delta_H(X_1,X_2)+C_1\varepsilon_2(\sigma_S)
	+\frac{2}{\min\{\sigma_1,\sigma_2\}}.
\end{align*}
But from the definition of $\varepsilon_m$
in~\eqref{eq:borne_explicite} we easily see 
that
$\varepsilon_2(t)\sim 16(\log t)/t$,
as $t\to\infty$. And since $\sigma_S\geq \min\{\sigma_1,\sigma_2\}$
and $t\mapsto (\log t)/t$ is decreasing for $t\geq e$, 
taking $C_2=17C_1+2$ and a sufficiently large
$N$ we obtain the desired result~\eqref{eq:1dstable}.
\end{proof}

\section{Generalized EPI and stability in
\texorpdfstring{$\IN^d$}{}
}
%%%%%%%%%%%%%%%%%%%%%%%%%%%%%%%%%%%%%%%%%%%%%%%%%%%%%%%%%%%%%%%%

\subsection{Log-concavity preliminaries}
%%%%%%%%%%%%%%%%%%%%%%%%%%%%%%%%%%%%%%%%%%%%%%%%%%%%%%%%%%%%%%%%
\label{s:prelim}

Recall the definitions and terminology
introduced in Section~\ref{s:isotropic}.
The generalized EPI in Theorem~\ref{EPIdIndepTh}
will be proved under a \rev{regularity condition} stated in terms of the 
following classes of p.m.f.s on $\IN^d$,
first introduced
in~\cite[Definition~2]{fradelizi:26}.

\begin{definition}
Let $c_1,c_2,c_3$ be nonnegative constants with $c_2>0$.
The class $\mathcal{C}(c_1, c_2, c_3)$ consists
of all p.m.f.s $p$ on $\IN^d$ with finite, positive
definite covariance,
that satisfy the following conditions:
\begin{enumerate}
\item[$(i)$]
$\;\displaystyle{\max_{k \in \IN^d} p(k) \leq \frac{c_1}{\sigma^d}},$
where $\sigma := [\det(\mathrm{Cov}(p))]^{\frac{1}{2d}}$;
\item[$(ii)$] 
$\;\displaystyle{p(k) \leq \frac{c_2}{\sigma^d} 
e^{-\frac{\|k\|_1}{c_2\sigma}}}$, 
for all $k \in \IN^d$ with $\|k\|_\infty \geq c_2\sigma$;
\item[$(iii)$]
$\;\displaystyle{\sum_{i=1}^d \sum_{k \in \IN^d} |p(k) - p(k - e_i)| 
\leq \frac{c_3}{\sigma}}$, where $(e_i)_{1\leq i\leq d}$ is
the standard basis of $\RL^d$.
\end{enumerate}
\end{definition}

As shown in~\cite{fradelizi:26},
the p.m.f.s of a family of centered,
log-concave and almost isotropic
random variables $(X_{\sigma})$
belong to some
$\mathcal{C}(c_1,c_2,c_3)$, for all 
large enough values \rev{of} $\sigma$. 
\rev{For a noncentered extension,~\eqref{eq:cell-cov} 
in the proof of Lemma~\ref{lemmaL1approx} below
bounds its mean by $O_d(1)$, so the translated exponential
bound in Lemma~\ref{lemmaL1approx} gives $(i)$ and $(ii)$.
For $(iii)$, sum the variations along lattice lines and use Lemma~\ref{lem:mixed}.}
Therefore,
\rev{for centered, almost isotropic families},
the requirement that $(p_\sigma)$ belong to
$\mathcal{C}(c_1,c_2,c_3)$ is weaker than
the assumption of log-concavity.
Note also that the class $\mathcal{C}(c_1,c_2,c_3)$ is increasing 
in terms of inclusion on each~$c_i$. 

We first observe that the determinant of the covariance
of p.m.f.s $p\in\mathcal{C}(c_1,c_2,c_3)$ 
is uniformly bounded away from zero:

\begin{lemma}\label{lem:low_bound_sigma}
For any p.m.f. $p$ on $\IN^d$, if 
$p \in \mathcal{C}(c_1,c_2,c_3)$ then,
$$
        [\det(\mathrm{Cov}(p))]^{\frac{1}{2d}} \geq \sigma_*(\rev{c_2,d}) > 0,
$$
    where $\sigma_*(\rev{c_2,d})$ depends only on $d$ and $c_2$.
\end{lemma}

\begin{proof}
   Write $\sigma := [\det(\mathrm{Cov}(p))]^{\frac{1}{2d}}$ 
and let $X \sim p$. We first notice that
    \begin{align}\label{eq:sigma_bound}
        \sigma^2 = [\mathrm{det}(\mathrm{Cov}(X))]^\frac{1}{d} 
	\leq \lambda_{\mathrm{max}}(\mathrm{Cov}(X)) 
	\leq \lambda_{\mathrm{max}}(\mathbb{E}[XX^T]) 
	\leq \mathrm{trace}(\mathbb{E}[XX^T]) = \mathbb{E}[\|X\|_2^2],
    \end{align}
where $\lambda_{\rm max}(A)$ denotes the maximal (real) 
eigenvalue of a real symmetric matrix $A$,
and we used the fact that if $A \preceq B$
then $\lambda_{\mathrm{max}}(A) \le \lambda_{\mathrm{max}}(B)$.

If $c_2 \sigma > 1$, then $\sigma > 1/c_2$. 

On the other hand, if $c_2 \sigma \le 1$, 
then any nonzero $k\in \IN^d$ satisfies
$\|k\|_\infty \ge 1\ge c_2 \sigma$,
and so,
$$\frac{\|k\|_1}{c_2 \sigma} = \frac{\|k\|_1}{2c_2 \sigma} 
+ \frac{\|k\|_1}{2c_2 \sigma} \geq \frac{1}{2c_2\sigma} 
+ \frac{\|k\|_1}{2}.$$ 
Using property~$(ii)$ of the definition
of $\clC(c_1,c_2,c_3)$ in combination with this bound,
we have,
$$
\mathbb{E}[\|X\|_2^2] = \sum_{k \neq 0} \|k\|_2^2 p(k) 
\leq \frac{c_2}{\sigma^d} e^{-1/(2c_2\sigma)}M_d, 
$$
where  $M_d$ is the 
constant
$$M_d:= \sum_{k\in \IN^d} \|k\|_2^2 e^{-\|k\|_1/2}<\infty.$$
Therefore, by~\eqref{eq:sigma_bound}, 
$$\sigma^{d+2} e^{1/(2c_2\sigma)} \le c_2 M_d,$$
where the left-hand side tends to $+\infty$
as $\sigma\downarrow 0$. This implies that 
there exists a constant $s(c_2,d)>0$ such that $\sigma > s(c_2,d)$. 

Taking $\sigma_*(c_2,d) = \mathrm{min}\{ 1/c_2, s(c_2,d)\}$ 
proves the lemma.
\end{proof}

In Proposition~\ref{thm:prop} we will 
generalize~\cite[Proposition~15]{fradelizi:26} to 
a convolution of independent but not necessarily 
identically distributed random vectors. 
For that, we will need the estimates in the following
two lemmas.

\begin{lemma}
\label{lem:sigma_a_bound}
    If $X$ has p.m.f.\ $p \in \mathcal{C}(c_1,c_2,c_3)$ 
and $\sigma^2 = [\mathrm{det}(\mathrm{Cov}(X))]^{1/d}$, then
$$        \lambda_{\mathrm{max}}(\rev{\mathrm{Cov}(X)}) 
\le \mathbb{E}[\|X\|_2^2] \le A(c_2,d) \sigma^2,
$$
where $A(c_2,d)$ depends only on $c_2$ and $d$.
\end{lemma}

\begin{proof}
The first inequality 
was already noted in~\eqref{eq:sigma_bound}. 
For the second, we first expand
\begin{align}
    \mathbb{E}[\|X\|_2^2] &= \sum_{k\in \IN^d} \|k\|_2^2 p(k)
	\nonumber\\
    &= \sum_{\|k\|_\infty < c_2 \sigma}\|k\|_2^2p(k)
    + \sum_{\|k\|_\infty \ge c_2 \sigma} \|k\|_2^2p(k).
    \label{twosums}
\end{align}
Let $S_1,S_2$ denote the two sums in~\eqref{twosums}.
For $S_1$, as
$\|k\|_2^2 \le d\|k\|_\infty^2 \le dc_2^2\sigma^2$, we have
$S_1 \le d c_2^2 \sigma^2$. 
For $S_2$, let
$$T(t) := \sum_{k\in \IN^d} \|k\|_2^2 e^{-\frac{\|k\|_1}{t}}.$$ 
We have
\begin{align*}
    T(t) &= \sum_{k\in \IN^d} \left( \sum_{i=1}^d |k_i|^2 \right)
    \prod_{j=1}^d e^{-|k_j|/t}\\
    &= \sum_{i=1}^d \sum_{k \in \IN^d} |k_i|^2 e^{-|k_i|/t}
    \prod_{j \neq i} e^{-|k_j|/t}\\
    &= d \left( \sum_{k \in \IN} |k|^2 e^{-|k|/t} \right)
    \left( \sum_{k\in \IN} e^{-|k|/t} \right)^{d-1}\\
    &= d \frac{2q(1+q)}{(1-q)^3}
    \left( \frac{1+q}{1-q} \right)^{d-1},
\end{align*}
where $q = e^{-1/t}$. Using the elementary bound
$e^x \ge 1+x$, $x\in\RL$, with $x = 1/t$ gives
$1-q \ge \frac{1}{1+t}$, and since $q \le 1$, we have
\begin{align}\label{eq:t_estimate}
    T(t) \le d 2^{d+1} (1+t)^{d+2}.
\end{align}
Now substituting the bound in part~$(ii)$ of the definition 
of the class $\clC(c_1,c_2,c_3)$ in $S_2$ and 
using~\eqref{eq:t_estimate}, we get
\begin{align*}
    S_2
    &
	% = \sum_{\|k\|_\infty \ge c_2\sigma} \|k\|_2^2p(k)
    \le \frac{c_2}{\sigma^d}T(c_2 \sigma)\\
    &\le d\frac{c_2 2^{d+1}}{\sigma^d} (1+c_2 \sigma)^{d+2}\\
    &\le d\frac{c_2 2^{d+1}}{\sigma^d}
    \left( \frac{1}{\sigma_*} +c_2\right)^{d+2}\sigma^{d+2}\\
    &= dc_2 2^{d+1}
    \left( \frac{1}{\sigma_*} + c_2 \right)^{d+2} \sigma^2,
\end{align*}
where the third inequality follows by Lemma~\ref{lem:low_bound_sigma}
and $\sigma_*=\sigma_*(c_2,d)$.
Using the bounds on $S_1$ and $S_2$ yields,
$$    \mathbb{E}[\|X\|_2^2]
    \le \left( dc_2^2 + dc_2 2^{d+1}
    \left( \frac{1}{\sigma_*} + c_2\right)^{d+2} \right) \sigma^2,
$$
and the result follows by taking
$A(c_2,d) := dc_2^2 + dc_2 2^{d+1}
[c_2+1/\sigma_*(c_2,d)]^{d+2}$.
\end{proof}

\begin{lemma}
\label{lem:a_estimate}
Suppose $p_1, \dots, p_n$ are p.m.f.s in $\mathcal{C}(c_1, c_2, c_3)$
with $\sigma_i = \mathrm{det}(\mathrm{Cov}(p_i))^{\rev{1/(2d)}}$, 
$1\leq i\leq n$,
and $\sigma = \mathrm{det}(\mathrm{Cov}(p_1 \ast \dots \ast p_n))^{\rev{1/(2d)}}$. 
Then, 
    \begin{align*}
        \frac{\sigma}{\sqrt{nA(c_2,d)}}
	\leq\max_{1\leq i\leq n} \sigma_i \le \sigma\rev{,}
    \end{align*}
for the same constant $A(c_2,d)$ as in Lemma~\ref{lem:sigma_a_bound}.
\end{lemma}

\begin{proof}
    Let $a = \mathrm{max}_i \sigma_i$.
Using Minkowski's inequality and independence we have,
$$
        \sigma^2 = \det(\mathrm{Cov}(p_1 \ast \dots \ast p_n))^{1/d} 
= \det \left( \sum_i \mathrm{Cov}(p_i) \right)^{1/d} 
\ge \sum_i \sigma_i^2 \ge a^2,
$$
which proves the upper bound.
For the lower bound, using Lemma~\ref{lem:sigma_a_bound} we 
have $\mathrm{Cov}(p_i) \preceq 
\lambda_{\mathrm{max}}(\mathrm{Cov}(p_i)) I_d \preceq 
A(c_2,d)\sigma_i^2 I_d$, and summing over $i$ gives
$\mathrm{Cov}(p_1 \ast \dots \ast p_n) \preceq A(c_2,d) 
(\sum_i \sigma_i^2)I_d$.
Therefore, $\lambda_{\mathrm{max}}(\mathrm{Cov}(p_1 \ast \dots \ast p_n)) 
\le A(c_2,d) \sum_i \sigma_i^2$, and hence
$$
        \sigma^2 \le \lambda_{\mathrm{max}}
(\mathrm{Cov}(p_1 \ast \dots \ast p_n)) \le A(c_2,d) 
\sum_i \sigma_i^2 \le nA(c_2,d) a^2,
$$
    concluding the proof. 
\end{proof}

\rev{In Proposition~\ref{thm:prop} and Theorems~\ref{thm:approximate}
and~\ref{EPIdIndepTh}, the class parameters $c_1(d),c_2(d),c_3(d)$ are
fixed and the implicit constants may depend on them.} Now we can show that, 
up to constants depending on the dimension and the number of p.m.f.s, 
the class $\mathcal{C}(c_1,c_2,c_3)$ is closed under convolution.

\begin{proposition}
\label{thm:prop}
Suppose $p_1, \dots, p_n \in \mathcal{C}(c_1(d), c_2(d), c_3(d))$ for 
some constants $c_1(d), c_2(d), c_3(d)$ depending on the dimension only. 
Then $q := p_1 \ast \dots \ast p_n \in \mathcal{C}\big( c'_1(d,n), 
c'_2(d,n), c'_3(d,n) \big)$, 
where $c_1'(d,n),c_2'(d,n),c_3'(d,n)$ are (possibly different) 
constants depending on $d$ and $n$.
\end{proposition}

\begin{proof}
Let $\sigma := \mathrm{det} (\mathrm{Cov}(q))^{\rev{1/(2d)}}$
and write
$\sigma_i = \mathrm{det}(\mathrm{Cov}(p_i))^{1/(2d)}$
for each $1\leq i\leq n$. We denote
$\sigma_{\mathrm{max}} := \max_i \sigma_i$ and
$\sigma_{\mathrm{min}} := \min_i \sigma_i$.
From Lemma~\ref{lem:a_estimate} we have the bounds
\begin{align}
    \frac{1}{\sqrt{nA(c_2,d)}}\sigma
    \;\leq\; \sigma_{\mathrm{max}}
    \;\leq\; \sigma.
    \label{eq:scales}
\end{align}

The proofs of~$(i)$ and~$(iii)$ in the definition
of the class $\clC$ follow the same route as 
the corresponding proof in~\cite{fradelizi:26}. 
For~$(i)$, writing $A=A(c_2,d)$ and
$i_0 \rev{\in} \mathrm{argmax}_i \sigma_i$, we have
$$\max_{k \in \IN^d}q(k)
    = \max_k \sum_{j \in \IN^d}
       \mathop{\ast}_{i \neq i_0} p_i(j)\,p_{i_0}(k-j)\\
    \leq \max_k p_{i_0}(k)
       \sum_{j \in \IN^d}\mathop{\ast}_{i \neq i_0}p_i(j),
$$
where $\mathop{\ast}_{i \neq i_0}p_i(j)$ stands for the convolution
of all $p_i$s except for $p_{i_0}$, 
and hence,
$$\max_{k \in \IN^d}q(k)
    \leq \max_k p_{i_0}(k)
    \leq \frac{c_1}{\sigma_{\mathrm{max}}^d}
    \leq \frac{c_1(nA)^{d/2}}{\sigma^d}
    = \frac{c_1'(d,n)}{\sigma^d},
$$
where $ c_1'(d,n):=c_1(nA)^{d/2}$ and 
we used~\eqref{eq:scales} at the last step. For~$(iii)$\rev{, writing $\delta_{e_i}$ for the point mass at $e_i$,} we have
$$    \sum_{i=1}^d \sum_{k \in \IN^d}|q(k)-q(k-e_i)|
    = \sum_{i=1}^d \|q-q\ast \rev{\delta_{e_i}}\|_1\\
    \leq \sum_{i=1}^d
       \|p_{i_0}-p_{i_0}\ast \rev{\delta_{e_i}}\|_1,
$$
so that, with 
$ c_3'(d,n):=c_3\sqrt{nA}$, we have
$$    \sum_{i=1}^d \sum_{k \in \IN^d}|q(k)-q(k-e_i)|
    \leq \frac{c_3}{\sigma_{\mathrm{max}}}
    \leq \frac{c_3\sqrt{nA}}{\sigma}
    = \frac{c_3'(d,n)}{\sigma}.
$$

The proof of~$(ii)$ needs more work.
We first prove the statement in
the case $n=2$, for two 
p.m.f.s. Let $p,q \in \mathcal{C}(c_1,c_2,c_3)$ and without
loss of generality take
$\sigma_{\mathrm{min}}=\sigma_p\leq\sigma_q=\sigma_{\mathrm{max}}$.
Let $K=4dc_2$.
For $\|k\|_\infty \geq K\sigma_{\mathrm{max}}$, 
\begin{align}\label{underbracesums}
    (p\ast q)(k)
    = \sum_{\|j\|_1 \leq \|k\|_1/2}p(j)q(k-j)
    + \sum_{\|j\|_1 > \|k\|_1/2}p(j)q(k-j).
\end{align}
Let $S_1,S_2$ denote the two sums in~\eqref{underbracesums}.
For $S_1$, we will use the estimate we have on $q$.
We first notice that we have the simple bounds
\begin{align*}
    \|k-j\|_1
    &\geq \big|\|k\|_1-\|j\|_1\big|
    \geq \frac{\|k\|_1}{2},\\
    \text{and}\quad \|k-j\|_\infty
    &\geq \frac{\|k\|_\infty}{2d}
    \geq \frac{K\sigma_{\mathrm{max}}}{2d}
    \geq c_2\sigma_{\mathrm{max}},
\end{align*}
which leads to
$$    S_1
    % &= \sum_{\|j\|_1 \leq \|k\|_1/2}p(j)q(k-j)\\
    \leq \sum_{\|j\|_1 \leq \|k\|_1/2}
       p(j)\frac{c_2}{\sigma_{\mathrm{max}}^d}
       e^{-\frac{\|k-j\|_1}{c_2\sigma_{\mathrm{max}}}}\\
    \leq \frac{c_2}{\sigma_{\mathrm{max}}^d}
       e^{-\frac{\|k\|_1}{2c_2\sigma_{\mathrm{max}}}}.
$$

For $S_2$, we use the estimate on $p$ to obtain
$$    \|j\|_\infty
    \geq \frac{\|j\|_1}{d}
    \geq \frac{\|k\|_1}{2d}
    \geq \frac{\|k\|_\infty}{2d}
    \geq \frac{K\sigma_{\mathrm{max}}}{2d}
    \geq c_2\sigma_{\mathrm{min}},
$$
which leads to
\begin{align}
    S_2
    % &= \sum_{\|j\|_1 > \|k\|_1/2}p(j)q(k-j) \nonumber\\
    &\leq \sum_{\|j\|_1 > \|k\|_1/2}
       q(k-j)\frac{c_2}{\sigma_{\mathrm{min}}^d}
       e^{-\frac{\|j\|_1}{c_2\sigma_{\mathrm{min}}}}
	\nonumber\\
    &\leq \sum_{\|j\|_1 > \|k\|_1/2}
       q(k-j)\frac{c_2}{\sigma_{\mathrm{min}}^d}
       e^{-\frac{\|k\|_1}{2c_2\sigma_{\mathrm{min}}}}
	\nonumber\\
    &\leq \frac{c_2}{\sigma_{\mathrm{min}}^d}
       e^{-\frac{\|k\|_1}{2c_2\sigma_{\mathrm{min}}}}.
	\label{eq:beta_bound}
\end{align}
We need to express this bound in terms of 
$\sigma_{\mathrm{max}}$ instead of $\sigma_{\mathrm{min}}$
so that we can use the estimate~\eqref{eq:scales}. 
To that end, we observe that
\begin{align}
    \frac{\|k\|_1}{2c_2\sigma_{\mathrm{min}}}
    \;\geq\;
    \frac{\|k\|_1}{4c_2\sigma_{\mathrm{min}}}
    + \frac{\|k\|_1}{4c_2\sigma_{\mathrm{max}}}.
    \label{eq:beta_alpha_ineq}
\end{align}
Writing
\[
    u := \frac{\|k\|_1}{4c_2\sigma_{\mathrm{min}}},
\]
so that
\(
    \frac{1}{\sigma_{\mathrm{min}}^d}
    = \left(\frac{4c_2u}{\|k\|_1}\right)^d
\)
and using the simple inequality $u^d e^{-u}\leq d!$, $u\geq 0$,
we easily obtain
\begin{align}
    \frac{1}{\sigma_{\mathrm{min}}^d}e^{-u}
    = \left(\frac{4c_2}{\|k\|_1}\right)^d u^d e^{-u}
    \leq \frac{d!\,(4c_2)^d}{\|k\|_1^d}
    \leq \frac{d!\,(4c_2)^d}{K^d\sigma_{\mathrm{max}}^d}
    \leq \frac{1}{\sigma_{\mathrm{max}}^d},
    \label{eq:beta_alpha_exp_ineq}
\end{align}
where we used that
$\|k\|_1\geq\|k\|_\infty\geq K\sigma_{\mathrm{max}}$ 
and the elementary bound $(d!)^{1/d}\leq d$, $d\geq 1$.
Therefore, combining~\eqref{eq:beta_bound},~\eqref{eq:beta_alpha_ineq} 
and~\eqref{eq:beta_alpha_exp_ineq}
yields
\begin{align}
    S_2
    \;\leq\;
    \frac{c_2}{\sigma_{\mathrm{max}}^d}
    e^{-\frac{\|k\|_1}{4c_2\sigma_{\mathrm{max}}}}.
\end{align}

Since obviously
$2c_2\sigma_{\mathrm{max}}\leq
4c_2\sigma_{\mathrm{max}}$,
the bound on $S_1$ may be weakened to match the exponent 
in the bound for $S_2$, finally giving that,
 for every $k\in\mathbb{Z}^d$ with
$\|k\|_\infty\geq K\sigma_{\mathrm{max}}$,
$$    (p\ast q)(k)
    = S_1+S_2\\
    \leq \frac{2c_2}{\sigma_{\mathrm{max}}^d}
       e^{-\frac{\|k\|_1}{4c_2\sigma_{\mathrm{max}}}}\\
    \leq \frac{K}{\sigma_{\mathrm{max}}^d}
       e^{-\frac{\|k\|_1}{K\sigma_{\mathrm{max}}}},
$$
which is precisely~$(ii)$ for $p\ast q$,
at the scale $\sigma_{\mathrm{max}}=\max(\sigma_p,\sigma_q)$
and with the constant $K=4dc_2$.
\rev{The argument used only $(ii)$ at the two assigned scales.}

We now iterate this bound and prove
the general case by induction. As noted earlier, the class is
increasing in $c_2$, so all the $p_i$ satisfy condition~$(ii)$ 
with any constant larger than $c_2$. Denoting
\[
    q_m := p_1\ast\dots\ast p_m
    \quad \text{and}\quad
    \sigma_{\mathrm{max},m}:=\max_{1\leq i\leq m}\sigma_i,
\]
we will show that $q_m$ satisfies~$(ii)$ at 
scale $\sigma_{\mathrm{max},m}$, i.e., that for
$\|k\|_\infty\geq C_{2,m}\sigma_{\mathrm{max},m}$ with $C_{2,m}:=(4d)^{m-1}c_2$,
\begin{align}
    q_m(k)
    \leq \frac{C_{2,m}}{\sigma_{\mathrm{max},m}^{\,d}}
    e^{-\frac{\|k\|_1}{C_{2,m}\sigma_{\mathrm{max},m}}}.
\end{align}

The case $m=1$ is the assumption on $p_1$. Assuming the claim for $m$, both $q_m$ and $p_{m+1}$ satisfy condition~$(ii)$ with the
constant $(4d)^{m-1}c_2$, at the scales
$\sigma_{\mathrm{max},m}$ and $\sigma_{m+1}$ respectively.
Applying the result for two p.m.f.s to the pair $(q_m,p_{m+1})$
with maximum scale
\[
    \max(\sigma_{\mathrm{max},m},\sigma_{m+1})
    =\sigma_{\mathrm{max},m+1}
\]
gives the claim for $m+1$ with the constant
$4d\cdot(4d)^{m-1}c_2=(4d)^m c_2$.

Taking $m=n$ and recalling
$\sigma_{\mathrm{max}}=\sigma_{\mathrm{max},n}=\max_i\sigma_i$,
we obtain, for
$\|k\|_\infty\geq C_{2,n}\sigma_{\mathrm{max}}$,
\begin{align}
    q(k)
    &\leq \frac{C_{2,n}}{\sigma_{\mathrm{max}}^d}
    e^{-\frac{\|k\|_1}{C_{2,n}\sigma_{\mathrm{max}}}}\\
    &\leq \frac{C_{2,n}(nA)^{d/2}}{\sigma^d}
    e^{-\frac{\|k\|_1}{C_{2,n}\sigma}}\\
    &\leq \frac{c_2'(d,n)}{\sigma^d}
    e^{-\frac{\|k\|_1}{c_2'(d,n)\sigma}},
\end{align}
where $ 
    c_2'(d,n):=(nA)^{d/2}C_{2,n}
    =(nA)^{d/2}(4d)^{n-1}c_2.$
But now
$\|k\|_\infty\geq c_2'(d,n)\sigma$
implies that
$\|k\|_\infty\geq C_{2,n}\sigma_{\mathrm{max}}$,
and condition~$(ii)$ follows 
from~\eqref{eq:scales},
concluding the proof.
\end{proof}

\subsection{Generalized EPI in \texorpdfstring{$\IN^d$}{}}
%%%%%%%%%%%%%%%%%%%%%%%%%%%%%%%%%%%%%%%%%%%%%%%%%%%%%%%%%%%%%%%%

The last thing we need in order to state and prove the
generalized EPI in $\IN^d$ is the observation that
the approximation argument used to prove 
\cite[Theorem~5]{fradelizi:26} in the case
of the convolution of $n$ identical p.m.f.s
immediately extends to the non-identical case.
\rev{Indeed, that argument estimates the entropy difference using only
conditions $(i)$--$(iii)$ for the mass function of the sum, which
Proposition~\ref{thm:prop} supplies in the present setting.}

\begin{theorem}[Entropy approximation in $\IN^d$]
\label{thm:approximate}
Suppose $X_1, \dots, X_n$ are independent random vectors on $\IN^d$ whose 
p.m.f.s $p_1, \dots, p_n$ belong to the class 
$\mathcal{C}(c_1(d), c_2(d), c_3(d))$. 
Let $U_1, \dots, U_n$ be i.i.d.\
random vectors, each uniformly distributed on $(0,1)^d$, 
and independent of the $X_i$.
Let $S_n := \sum_{i=1}^n X_i$, 
       $ U^{(n)} := \sum_{i=1}^n U_i$ and  
       $ \sigma := [\det (\mathrm{Cov}(S_n))]^{\frac{1}{2d}}.$

Then, as $\sigma \to \infty$, 
    \begin{align}
        \big| h\big(S_n + U^{(n)}\big) - H(S_n) \big|
        \;=\; O_{d,n}\!\left( \frac{\log \sigma}{\sigma} \right).
    \end{align}
\end{theorem}

The generalized EPI in $\IN^d$ now follows
along exactly the same lines as the
corresponding one-dimensional result, 
Theorem~\ref{noniidoned}, using the vector form of the generalized EPI
in~\cite[Remark~14]{madiman:07} and applying Theorem~\ref{thm:approximate}
to the full sum. For each nonempty subset, conditioning on all but one of
its uniform summands gives the same lower bound as in dimension one.

\begin{theorem}[Generalized EPI in $\IN^d$]
\label{EPIdIndepTh}
Suppose $X_1, \dots, X_n$ are independent random vectors on $\IN^d$ 
with almost isotropic extensions, and with 
p.m.f.s belonging to $\mathcal{C}(c_1(d), c_2(d), c_3(d))$.
Let $S_n := \sum_{i=1}^n X_i$ and
$\sigma := \rev{[\det (\mathrm{Cov}(S_n))]}^{\frac{1}{2d}}$.
Then, for any 
nonempty collection $\clC$
of nonempty subsets of
$\{1,\dots,n\}$, 
as $\sigma\to\infty$ we have
\begin{align}
H\Bigl(\sum_{i=1}^n X_i\Bigr)
\;\geq\;
\frac{d}{2}\log\left(
\frac1r\sum_{A\in\mathcal{C}}
\exp\left\{\frac{2}{d}
H\Bigl(\sum_{i\in A}X_i\Bigr)\right\}
\right)
-O_{d,n}\left(\frac{\log\sigma}{\sigma}\right),
\end{align}
where
$$
r = \max_{1\leq i\leq n}
\bigl|\{A\in\mathcal{C}:i\in A\}\bigr|.
$$
In particular, 
\begin{align}
H\Bigl(\sum_{i=1}^n X_i\Bigr)
\;\geq\;
\frac1{|\mathcal{C}|}
\sum_{A\in\mathcal{C}}H\Bigl(\sum_{i\in A}X_i\Bigr)
+\frac{d}{2}\log\frac{|\mathcal{C}|}{r}
-O_{d,n}\!\left(\frac{\log\sigma}{\sigma}\right).
\end{align}
\end{theorem}

\subsection{Stability in \texorpdfstring{$\IN^d$}{}}
%%%%%%%%%%%%%%%%%%%%%%%%%%%%%%%%%%%%%%%%%%%%%%%%%%%%%%%%%%%%%%
\label{discreteStabilitySec}

In this section we state and
prove Theorem~\ref{discreteStabilityTh} below, 
which is a more general version of 
Theorem~\ref{discreteStabilityThIntro} 
stated in the Introduction. 

Recall that the 
Poincar{\'e} constant of a random vector $X$ in $\mathbb R^d$ is 
$$
C_P(X) = \sup{\frac{\mathrm{Var}{(g(X))}}
{\mathbb{E}\big[\big\|\nabla g(X)\big\|_2^2\big]}},
$$
where the supremum is over all functions $g \in C^1(\mathbb R^d)$
\rev{with finite variance and finite, positive denominator}. 
In order to establish the one-dimensional stability 
estimate~\cite[Theorem~11]{EPI:26toappear}
in the case of i.i.d.\ random variables in $\IN$, it was
shown that if $X$ is log-concave on $\mathbb Z$ and $U\sim U(0,1)$
is independent of $X$,
then $X+U$ has Poincar{\'e} constant at most a constant 
times $\mathrm{Var}(X)$,
provided the variance is larger than an absolute constant.
As it turns out, this fails in higher dimensions.

The following example shows that there exists a log-concave 
random vector $X$ in $\mathbb{Z}^{\rev{3}}$ with an
isotropic log-concave extension, such that, for
$U\sim\mathrm{Uni}((0,1)^3)$ independent of $X$,
\[
C_P(X+U)=\infty,
\]
while
$\det(\operatorname{Cov}(X)) < \infty.$

\begin{example} 
\label{counterexample}
{\em 
Consider the tetrahedron
\[
K:=\operatorname{conv}\left\{
(1,1,1),\,
(1,-1,-1),\,
(-1,1,-1),\,
(-1,-1,1)
\right\}\subset\mathbb{R}^3.
\]
The set of its lattice points is
\[
S:=K\cap\mathbb{Z}^3
=\{0,\pm e_1,\pm e_2,\pm e_3\}
\cup
\left\{
(1,1,1),(1,-1,-1),
(-1,1,-1),(-1,-1,1)
\right\}.
\]
Let $X$ be uniformly distributed on $S$.
Then the function
\[
f(x)=\frac{1}{11}\mathbf{1}_K(x),
\qquad x\in\mathbb{R}^3,
\]
is log-concave and satisfies
$f(k)=\mathbb{P}(X=k)$ for every
$k\in\mathbb{Z}^3$,
so $X$ is log-concave. \rev{
Since $K$ is invariante under
coordinate permutations and simultaneous sign
changes of two coordinates,
its uniform law, the normalized
extension, has covariance proportional to $I_3$.}
In fact, it is easy to see that
$\mathbb{E}(X)=0$ and $\COV(X)=\frac{6}{11}I_3$,
so $X$ is isotropic and 
$\sigma^2
:=[\det(\operatorname{Cov}(X))]^{1/3}$ is finite.

Now let $U$ be independent of $X$ and uniformly
distributed on $(0,1)^3$.
The support of $X+U$ is the union
of the eleven closed unit cubes
\[
F=\bigcup_{k\in S}(k+[0,1]^3).
\]
Consider the cube
\[
A=(1,1,1)+[0,1]^3=[1,2]^3.
\]
It has no two-dimensional face in common with any
other cube in $F$. In fact, its intersection with the union of the
other ten cubes is exactly
\[
E=
\bigl([1,2]\times\{1\}\times\{1\}\bigr)
\cup
\bigl(\{1\}\times[1,2]\times\{1\}\bigr)
\cup
\bigl(\{1\}\times\{1\}\times[1,2]\bigr).
\]
Thus $A$ is attached to the rest of the support
only along three line segments.

Now it is a standard construction (e.g., by \cite[Proposition 2.25]{lee:book}) to find a sequence of smooth functions $g_{\varepsilon}(x)$ with 
$$
g_{\varepsilon}(x) \approx 1, \quad x \in A
$$
and 
$$
g_{\varepsilon}(x) = 0, \quad x \in F \ \backslash \ A,
$$
so that
\[
\frac{
\operatorname{Var}(g_\varepsilon(X+U))
}{
\mathbb{E}
\|\nabla g_\varepsilon(X+U)\|_2^2
}
\xrightarrow{}\infty \quad \text{as } \varepsilon \to 0. 
\]
It follows that
\[
C_P(X+U)=\infty.
\]
}   
\end{example}

To avoid this obstruction we proceed via a different route: we 
approximate the entropy of a discrete log-concave random \rev{vector}
with the differential entropy of its \rev{normalized} continuous log-concave extension 
and then apply the continuous stability result of~\rev{\cite[Theorem~2]{eldan:20}}
to that extension. 
First we need a technical estimate, 
similar to~\cite[Lemma~25]{fradelizi:26}: 

\begin{lemma}\label{lem:mixed}
Let $f:\R^d\to\R_+$ be a centered, almost isotropic log-concave density,
and let $\sigma = \rev{[\det(\mathrm{Cov}(f))]^{1/(2d)}}$. 
For $1\le j\le d$ let $\alpha\in\R^{d-j}$ and write 
$x=(y,t,\ell)$ with $y\in\R^{j-1}$, $t\in\R$, 
$\ell\in\R^{d-j}$. Then, as $\sigma\to\infty$, 
\[
    \int_{\R^{j-1}}\ \sum_{\ell\in\IN^{d-j}+\alpha}\ \sup_{t\in\R}f(y,t,\rev{\ell})\, dy
    =O_d\left(\frac{1}{\sigma}\right),
\]
uniformly in $j$ and $\alpha$.
\end{lemma}

\begin{proof}
As in~\rev{\cite[Lemmas~24--25 and Remark~38]{fradelizi:26}}, setting 
$\lambda:=c_d f(0)^{-1/d}$ \rev{for a dimensional constant $c_d$,} we have

\[
    f(x)\le f(0)\,2^{-\|x\|_2/\lambda}\ \text{ for }\|x\|_2\ge\lambda,
    \qquad
    \frac{c_d\,\sigma}{L_d}\ \le\ \lambda\ \le\ c_d\sqrt{2\pi e^3}\,\sigma ,
\]
 \rev{where $L_f:=\sigma(\sup f)^{1/d}$ is the isotropic constant of $f$
and $L_d$ denotes its supremum over log-concave densities in dimension $d$.}
\rev{We} assume throughout that $\sigma$ is large enough that
$\lambda\sqrt d\ge1$.

Denote by $w:=(y,\ell)\in\R^{d-1}$ the vector of the $d-1$ coordinates 
other than the $j$th, 
set $F(w):=\sup_{t\in\R}f(y,t,\rev{\ell})$,
and write
$\mu$ for the measure against which $w$ 
is integrated, that is, Lebesgue measure in the first $(j-1)$ coordinates 
times counting measure on $\IN+\alpha_i$ in the last $(d-j)$ coordinates.

The quantity to be bounded is $\int_{\R^{d-1}}F\,d\mu$, and we split it into two regimes:
\begin{align}\label{eq:int_f}
    \int_{\R^{d-1}}F\,d\mu =\int_{\|w\|_\infty\le\lambda}F\,d\mu+\int_{\|w\|_\infty>\lambda}F\,d\mu.
\end{align}

We first prove that each of the $d-1$ one-dimensional 
factors $\mu_i$ of $\mu$ satisfies
\begin{equation}\label{eq:factor}
    \mu_i\bigl([-\lambda,\lambda]\bigr)\le 4\lambda\sqrt d
    \qquad\text{and}\qquad
    \int_{\R}2^{-|s|/(\lambda\sqrt d)}\,d\mu_i(s)\le 4\lambda\sqrt d .
\end{equation}
If $\mu_i$ is counting measure on $\IN+\alpha_i$, the first bound is $\big|\{s\in\IN+\alpha_i:|s|\le\lambda\}\big|\le2\lambda+1\le4\lambda\sqrt d$. For the second, put $x:=2^{-1/(\lambda\sqrt d)}$ so that $x\in[\tfrac12,1)$ and $\lambda\sqrt d(1-x)\ge\tfrac12$. The nonnegative points 
of $\IN+\alpha_i$ are $0\leq s_0<s_0+1<\cdots$, 
hence 
$$\sum_{k\ge0}x^{s_0+k}\le\frac{1}{1-x}\le2\lambda\sqrt d.$$
The negative points are handled symmetrically, and adding the two gives 
$4\lambda\sqrt d$. In particular the shift $\alpha_i$ plays no role. 

If $\mu_i$ is Lebesgue measure, both bounds are immediate, 
since $\mu_i([-\lambda,\lambda])=2\lambda$ and 
$$\int_\R 2^{-|s|/(\lambda\sqrt d)}ds=
\frac{2\lambda\sqrt d}{\log2}\le3\lambda\sqrt d.$$

For the first range in~\eqref{eq:int_f}, bounding $F\le\rev{\sup} f$ and 
using~\eqref{eq:factor} together with $\rev{\sup} f=L_f^d/\sigma^d$ 
and $\lambda\le c_d\sqrt{2\pi e^3}\,\sigma$, we get
\[
    \int_{\|w\|_\infty\le\lambda}F\,d\mu
    \ \le\ (\rev{\sup} f)\prod_{i=1}^{d-1}\mu_i\bigl([-\lambda,\lambda]\bigr)
    \ \le\ \frac{L_d^d}{\sigma^d}\,(4\lambda\sqrt d)^{d-1}
    \ =\ O_d\!\left(\frac1\sigma\right).
\]

For the second range in~\eqref{eq:int_f}, we observe that $F$ obeys 
the same pointwise bound as $\rev{\sup}_{k}f(k,\ell)$ does 
in~\cite[Lemma~25]{fradelizi:26}. Let $\|w\|_\infty>\lambda$. For 
every $t\in\R$ we have $\|(y,t,\ell)\|_2\ge\|w\|_2\ge\|w\|_\infty>\lambda$, 
so the concentration bound applies, 
and since $\|(y,t,\ell)\|_2\ge\|w\|_2\ge\|w\|_1/\sqrt d$,
\[
    f(y,t,\ell)\ \le\ f(0)\,2^{-\|w\|_1/(\lambda\sqrt d)} .
\]
The right-hand side does not depend on $t$, hence $F(w)\le f(0)\,2^{-\|w\|_1/(\lambda\sqrt d)}$. The upper bound factorises over the $d-1$ coordinates of $w$, so by Fubini's theorem and~\eqref{eq:factor},
\[
    \int_{\|w\|_\infty>\lambda}F\,d\mu
    \ \le\ f(0)\prod_{i=1}^{d-1}\int_\R 2^{-|s|/(\lambda\sqrt d)}d\mu_i(s)
    \ \le\ f(0)\,(4\lambda\sqrt d)^{d-1} .
\]
Finally, $f(0)\lambda^{d-1}=c_d^{\,d-1}f(0)^{1/d}$ by the definition of $\lambda$, and $f(0)\le\rev{\sup} f=L_f^d/\sigma^d$, so that

\[
    \int_{\|w\|_\infty>\lambda}F\,d\mu
    \ \le\ (4\sqrt d\,c_d)^{d-1}\,\frac{L_d}{\sigma}
    \ =\ O_d\!\left(\frac1\sigma\right).
\]

Adding the two bounds in the corresponding regimes completes the proof.
\end{proof}

The shift by $\alpha$ is useful when applying the lemma to densities of random variables that are not necessarily centered.

\begin{lemma}
\label{lemmaL1approx}
Let $X$ be a log-concave random vector on $\IN^d$ with p.m.f.\ $p$,
let $U$ be a uniform random vector on $[0,1]^d$ independent of $X$,
and let $g$ denote the density of $X+U$.
Let $f:=e^{-V}$ be an almost isotropic log-concave extension of $p$
and denote its normalization by
$\tilde f:=f/\int_{\R^d}f$.
Let \( \sigma=[\det(\mathrm{Cov}(X))]^{1/(2d)} \). 
Then, as $\sigma\to\infty$,
\[
    \|g-\tilde f\|_{L^1}=O_d(1/\sigma).
\]
\end{lemma}

\begin{proof}
We first notice that
$g(x)=p(\lfloor x\rfloor)=f(\lfloor x\rfloor)$
almost everywhere. Write 
$$  B
    =\int_{\R^d}|f(x)-f(\lfloor x\rfloor)|\,dx\\
    =\sum_{k\in\IN^d}
      \int_{k+[0,1)^d}|f(x)-f(k)|\,dx.
$$
Letting $I:=\int_{\R^d}f$, we have
\begin{align*}
    \|g-\tilde f\|_{L^1}
    &\leq\|g-f\|_{L^1}+\|f-\tilde f\|_{L^1}\\
    &=B+|I-1|\\
    &\leq2B,
\end{align*}
where we used
\[
    |I-1|
    =\left|\int_{\R^d}(f(x)-g(x))\,dx\right|
    \leq B,
\]
for the last inequality.

Now we bound $B$.
For $x\in k+[0,1)^d$, let $x^{(0)}=k$ and
\[
    x^{(j)}=(x_1,\dots,x_j,k_{j+1},\dots,k_d),
    \qquad 1\leq j\leq d,
\]
so that $x^{(d)}=x$. We notice that
\[
    |f(x)-f(k)|
    \leq\sum_{j=1}^d
    |f(x^{(j)})-f(x^{(j-1)})|.
\]
For every $j\in\{1,\dots,d\}$, $x^{(j)}$ and $x^{(j-1)}$
only differ at the $j$th coordinate.
For $y\in\R^{j-1}$, $m\in\IN$ and $\ell\in\IN^{d-j}$, set
\[
    V_j(y,m,\ell)
    :=\sup_{t,t'\in[m,m+1]}
      |f(y,t,\ell)-f(y,t',\ell)|.
\]
Using the notation $x_{<j}:=(x_1,\dots,x_{j-1})$ and
$x_{>j}:=(x_{j+1},\dots,x_d)$, we then have, for $x\in k+[0,1)^d$,
\[
    |f(x)-f(k)|
    \leq\sum_{j=1}^d
      |f(x^{(j)})-f(x^{(j-1)})|
    \leq\sum_{j=1}^dV_j(x_{<j},k_j,k_{>j}).
\]
Thus,
\begin{align*}
    B
    &\leq
    \sum_{k\in\IN^d}\int_{k+[0,1)^d}
    \sum_{j=1}^dV_j(x_{<j},k_j,k_{>j})\,dx\\
    &=
    \sum_{j=1}^d\sum_{k\in\IN^d}
    \int_{[0,1)^{j-1}}
    V_j(k_{<j}+u,k_j,k_{>j})\,du\\
    &=
    \sum_{j=1}^d\sum_{k_j\in\IN}
    \sum_{\ell\in\IN^{d-j}}
    \int_{\R^{j-1}}V_j(y,k_j,\ell)\,dy\\
    &\leq
    2\sum_{j=1}^d
    \int_{\R^{j-1}}
    \sum_{\ell\in\IN^{d-j}}\sup_{t\in\R}f(y,t,\ell)\,dy.
\end{align*}

{\revisioncolor{}The last inequality holds because the sum of the oscillations
of a unimodal section on consecutive unit intervals is at most twice its supremum.
Writing $\mu=\int x\tilde f(x)\,dx$ and
$s=[\det(\mathrm{Cov}(\tilde f))]^{1/(2d)}$, apply Lemma~\ref{lem:mixed}
to $\tilde f(\,\cdot+\mu)$ with lattice shift $-\mu_{>j}$. This gives
$B=O_d(I/s)$, hence $I=1+O_d(s^{-1})$ since $|I-1|\le B$.

To compare the covariances, put $u=(\tilde f)^{1/2}$ and
$w(x)=1+\|x-\mu\|_2^2/s^2$. The exponential bound in the proof of
Lemma~\ref{lem:mixed} gives $u(x)\le C_ds^{-d/2}e^{-c_d\|x-\mu\|_1/s}$.
Applying the same coordinate telescoping to $u$ gives
$\int |u(x)-u(\lfloor x\rfloor)|\,dx=O_d(s^{d/2-1})$, since
each integral or shifted lattice sum of the exponential factor in one of
the $d-1$ remaining coordinates is $O_d(s)$, uniformly in the shift.
For $k=\lfloor x\rfloor$ that bound also gives
$w(x)(u(x)+u(k))=O_d(s^{-d/2})$. Multiplying and using $g(x)=Iu(k)^2$,
$I=1+O_d(s^{-1})$ and $\int w\tilde f=O_d(1)$, we obtain
$\int w|g-\tilde f|=O_d(s^{-1})$.
Thus the first and second moments about $\mu$ differ by $O_d(1)$
and $O_d(s)$, respectively. Recentring and using 
the fact that
$\E(U)=(1/2,\ldots,1/2)$
and $\mathrm{Cov}(X+U)=\mathrm{Cov}(X)+I_d/12$, yields
\begin{equation}
\label{eq:cell-cov}
 \|\E X-\mu\|_2=O_d(1),\qquad
 \|\mathrm{Cov}(X)-\mathrm{Cov}(\tilde f)\|_{\rm op}=O_d(s).
\end{equation}
Since $\lambda_{\min}(\mathrm{Cov}(\tilde f))\ge s^2/2$ eventually
by almost isotropicity, the relative covariance error is $O_d(s^{-1})$.
Taking determinants gives $\sigma=s+O_d(1)$, which proves the claim.}
\end{proof}

\begin{lemma}
Suppose $X_1,X_2$ are independent log-concave random vectors on
$\mathbb Z^d$ with p.m.f.s $p_1,p_2$ and almost isotropic
log-concave extensions $f_1,f_2$.
Let
   $ \tilde f_i:=f_i/\int_{\R^d}f_i,
     i=1,2,$
and let $\tilde X_1,\tilde X_2$ be independent random vectors
with densities $\tilde f_1,\tilde f_2$, respectively.
Let $U_1,U_2$ be i.i.d.\ uniforms on $(0,1)^d$,
independent of $(X_1,X_2)$, and write 
   $ \sigma_i:=[\det(\mathrm{Cov}(\tilde X_i))]^{1/(2d)}$ 
and $\sigma:=\min\{\sigma_1,\sigma_2\}.$
Then, as $\sigma\to\infty$,
\begin{equation}\label{1entestimate}
    |h(\tilde X_i)-h(X_i+U_i)|
    =O_d\left(\frac{\log\sigma}{\sigma}\right),
    \qquad i=1,2,
\end{equation}
and
\begin{equation}\label{2entestimate}
    |h(\tilde X_1+\tilde X_2)
      -h(X_1+U_1+X_2+U_2)|
    =O_d\left(\frac{\log\sigma}{\sigma}\right).
\end{equation}
\end{lemma}

\begin{proof}
Write $g_i:=f_{X_i+U_i}$ and
$\mu_i:=\mathbb E(\tilde X_i)$, for $i=1,2$.
By almost isotropicity,
\begin{equation}\label{momentbound}
    \int_{\R^d}\tilde f_i(x)\|x-\mu_i\|_2^2\,dx
    =O_d(\sigma_i^2),
\end{equation}
and by~\rev{\eqref{eq:cell-cov}},
\[
    \sum_{k\in\IN^d}p_i(k)\|k-\mu_i\|_2^2
    =O_d(\sigma_i^2).
\]
Therefore, we also have
\begin{equation} \label{gsecondmoment}
    \int_{\R^d}g_i(x)\|x-\mu_i\|_2^2\,dx
    =O_d(\sigma_i^2).
\end{equation}
Moreover, by the classical bounds on the isotropic constant,
$\|\tilde f_i\|_\infty\leq C_d/\sigma_i^d$.

Now,
from the proof of
Lemma~\ref{lemmaL1approx}, we see that $\int_{\R^d}f_i\leq2$ for sufficiently
large $\sigma_i$, and hence
\[
    \|g_i\|_\infty
    \leq\|f_i\|_\infty
    =\left(\int_{\R^d}f_i\right)\|\tilde f_i\|_\infty
    =O_d(\sigma_i^{-d}).
\]
Using Lemma~\ref{lemmaL1approx} again gives,
\[
    \|\tilde f_i-g_i\|_1=O_d(\sigma_i^{-1}),
\]
and applying \cite[Theorem~1]{ghourchian:17}
to $(\tilde X_i-\mu_i)/\sigma_i$ and
$(X_i+U_i-\mu_i)/\sigma_i$ we obtain
\[
    |h(\tilde X_i)-h(X_i+U_i)|
    =O_d\left(\frac{\log\sigma_i}{\sigma_i}\right),
\]
and~\eqref{1entestimate} follows.

By the convolution inequality for the $L^1$ distance,
\begin{align*}
    \|\tilde f_1*\tilde f_2-g_1*g_2\|_1
    &\leq
    \|\tilde f_1-g_1\|_1+\|\tilde f_2-g_2\|_1\\
    &=O_d\left(\frac{1}{\sigma_1}+\frac{1}{\sigma_2}\right)
    =O_d(1/\sigma).
\end{align*}
Moreover, writing $\sigma_{\mathrm{max}}:=\max\{\sigma_1,\sigma_2\}$, 
we have by~\eqref{momentbound} and~\eqref{gsecondmoment}, 
\begin{align*}
    \int_{\R^d}(\tilde f_1*\tilde f_2)(x)
    \|x-\mu_1-\mu_2\|_2^2\,dx
    &=O_d(\sigma_{\mathrm{max}}^2),\\
\mbox{and}\quad
    \int_{\R^d}(g_1*g_2)(x)
    \|x-\mu_1-\mu_2\|_2^2\,dx
    &=O_d(\sigma_{\mathrm{max}}^2),
\end{align*}
and, since $\|\tilde f_1*\tilde f_2\|_\infty \leq \rev{\min\{\|\tilde f_1\|_{\infty},\|\tilde f_2\|_{\infty}\}}$ and similarly for $g_1\ast g_2$, we get the bounds
\[
    \|\tilde f_1*\tilde f_2\|_\infty,
    \ \|g_1*g_2\|_\infty
    =O_d(\sigma_{\mathrm{max}}^{-d}).
\]
Now~\eqref{2entestimate} follows by
applying~\cite[Theorem~1]{ghourchian:17}
after translating both distributions by $-\mu_1-\mu_2$
and dividing by $\sigma_{\mathrm{max}}$.
\end{proof}

The well-known KLS conjecture, which was recently 
resolved~\cite{KLS1,KLS2,KLS3}, asserts that there exists 
an absolute constant $C'$, such that 
\begin{equation} \label{KLSeq}
    C_P(X) \leq C',
\end{equation}
for every log-concave vector $X$ with 
identity covariance, where $C_P(X)$ is 
the Poincar{\'e} constant of $X$.
We will use the KLS inequality to bound 
the Poincar{\'e} constant that arises due to the 
application of the continuous result from~\cite{eldan:20}.

\begin{theorem}[EPI stability in $\IN^d$]
\label{discreteStabilityTh}
Suppose $X,Y$ are independent, centered log-concave random vectors 
in $\mathbb Z^d$ with almost isotropic extensions,
and write $\tilde X,\tilde Y$ for \rev{independent} random vectors with
densities given by the normalized extensions of $X$ and $Y$,
respectively. Define
$$
K_{\tilde X}:=\operatorname{Cov}(\tilde X),\quad
K_{\tilde Y}:=\operatorname{Cov}(\tilde Y),\quad
K:=\frac12(K_{\tilde X}+K_{\tilde Y}),
$$
and also
$$
\sigma_X:=[\det(\operatorname{Cov}(X))]^{1/(2d)},\quad
\sigma_Y:=[\det(\operatorname{Cov}(Y))]^{1/(2d)},\quad
\sigma:=\min\{\sigma_X,\sigma_Y\}.
$$

There is a universal constant
$c>0$ such that, as $\sigma\to\infty$,
\begin{align} 
\nonumber
&H(X+Y)-\frac12H(X)-\frac12H(Y)-\frac d2\log 2\\ \label{lambdasconcl}
&\ge
c\left(
\frac{
\min\{\lambda_{\min}(K_{\tilde X}),
       \lambda_{\min}(K_{\tilde Y})\}
\,\lambda_{\min}(K)
}{
\max\left\{
\frac{\lambda_{\max}(K_{\tilde X})}{\lambda_{\min}(K_{\tilde X})},
\frac{\lambda_{\max}(K_{\tilde Y})}{\lambda_{\min}(K_{\tilde Y})}
\right\}\lambda_{\max}(K)^2
}
\right)^3
\left[
D\!\left(X\middle\|Z^{(\mathbb Z^d)}\right)
+
D\!\left(Y\middle\|Z^{(\mathbb Z^d)}\right)
\right]
-O_d\!\left(\frac{\log\sigma}{\sigma}\right),
\end{align}
where
$Z^{(\mathbb Z^d)}$ denotes a Gaussian
with zero mean and
covariance
$
\frac12\left(\operatorname{Cov}(X)+\operatorname{Cov}(Y)\right),
$
discretized on $\mathbb Z^d$. 

Consequently, if \rev{$0<C_1\le C_2<\infty$ are fixed and}
$C_1 \leq \frac{\sigma_X}{\sigma_Y} \leq C_2$, then
\rev{there are constants $C=C(C_1,C_2)$, independent of the dimension,
and $C_{d,C_1,C_2}$} such that
\begin{equation} \label{discreteStabilityZd}
D\!\left(X\middle\|Z^{(\mathbb Z^d)}\right)
+
D\!\left(Y\middle\|Z^{(\mathbb Z^d)}\right)
 \leq
C
\left[H(X+Y)-\frac12H(X)-\frac12H(Y)-\frac d2\log 2
\right]+\rev{C_{d,C_1,C_2}}\frac{\log \sigma}{\sigma}
\end{equation}
\rev{for all sufficiently large $\sigma$ along the given families.}
\end{theorem}

\begin{proof}
\rev{To apply~\cite[Theorem~2]{eldan:20} with $\lambda=\tfrac12$,
consider} the standardized vectors
\[
\widehat X:=K^{-1/2}[\tilde X-\mathbb E(\tilde X)]
\quad \text{and} \quad 
\widehat Y:=K^{-1/2}[\tilde Y-\mathbb E(\tilde Y)],
\]
\rev{write $K_V=\operatorname{Cov}(V)$,} and set
\[
C_P:=
\max\left\{
\frac{C_P(\hat X)}{\lambda_{\min}(K_{\hat X})},
\frac{C_P(\hat Y)}{\lambda_{\min}(K_{\hat Y})}
\right\}.
\]
By the KLS bound~\eqref{KLSeq}, 
\begin{equation} 
C_P \leq C' \max\left\{
\frac{\lambda_{\max}(K_{\hat X})}{\lambda_{\min}(K_{\hat X})},
\frac{\lambda_{\max}(K_{\hat Y})}{\lambda_{\min}(K_{\hat Y})}
\right\},
\label{CPbound}
\end{equation}
where $C'$ is absolute and independent of the dimension. 

Note also that $\mathrm{Cov}(\hat{X}) + \mathrm{Cov}(\hat{Y}) = 2I_d$. 
Therefore, from~\cite[Theorem~2]{eldan:20} and 
using $\lambda_{\min}(K_{\hat{X}}) \geq 
\frac{\lambda_{\min}(K_{\tilde{X}})}{\lambda_{\max}(K)}$, we get
\begin{align} \nonumber
&h(\hat X+\hat Y)
-\frac12h(\hat X)-\frac12h(\hat Y)-\frac d2\log 2\\ \nonumber
&\quad\ge
c_0\left(
\frac{
\min\{\lambda_{\min}(K_{\hat X}),
       \lambda_{\min}(K_{\hat Y})\}
}{C_P}
\right)^3
\bigl[D(\hat X\|\rev{G})+D(\hat Y\|\rev{G})\bigr]\\ \nonumber
&\quad\ge
c_0\left(
\frac{
\min\{\lambda_{\min}(K_{\tilde X}),
       \lambda_{\min}(K_{\tilde Y})\}
}{
C_P\,\lambda_{\max}(K)
}
\right)^3
\bigl[D(\hat X\|\rev{G})+D(\hat Y\|\rev{G})\bigr]
\\
&\quad\ge
c\left(
\frac{
\min\{\lambda_{\min}(K_{\tilde X}),
       \lambda_{\min}(K_{\tilde Y})\}
\,\lambda_{\min}(K)
}{
\max\left\{
\frac{\lambda_{\max}(K_{\tilde X})}
     {\lambda_{\min}(K_{\tilde X})},
\frac{\lambda_{\max}(K_{\tilde Y})}
     {\lambda_{\min}(K_{\tilde Y})}
\right\}\lambda_{\max}(K)^2
}
\right)^3
\bigl[D(\hat X\|\rev{G})+D(\hat Y\|\rev{G})\bigr]\rev{,}
\label{eldanmikineq}
\end{align}
where $\rev{G}$ is the standard Gaussian,
and the final inequality follows by~\eqref{CPbound}
\rev{and $\lambda_{\max}(K_{\hat X})\le
\lambda_{\max}(K_{\tilde X})/\lambda_{\min}(K)$ (and likewise for $Y$),}
with $c = c_0/(C')^3$.

Now we approximate the entropies on the left-hand side and the relative entropies on the right-hand side with the corresponding discrete quantities. \rev{Theorem~\ref{thm:approximate} gives}
\[
h(X+U_1+Y+U_2)
=
H(X+Y)+O_d\!\left(\frac{\log\sigma}{\sigma}\right),
\]
\rev{since the determinant scale of $X+Y$ is at least $\sigma$.
By invariance of the deficit under centering and common invertible linear maps, this, together}
with~\eqref{1entestimate},~\eqref{2entestimate}, 
and
\rev{$h(X+U_1)=H(X)$ and $h(Y+U_2)=H(Y)$, yields} 
\begin{equation} \label{LHSapprox}
h(\hat X+\hat Y)
-\frac12h(\hat X)-\frac12h(\hat Y) = H(X+Y) - \frac12H(X)-\frac12H(Y)+ O_d(\log\sigma/\sigma).
\end{equation}

\rev{For the discrete Gaussian, write $K_{\mathbb Z}=(\operatorname{Cov}(X)+\operatorname{Cov}(Y))/2$,
$A=K_{\mathbb Z}^{-1}$, $\phi=\phi_{0,K_{\mathbb Z}}$, and let $q(k)$ be the mass of the cell $k+[0,1)^d$.
For $u\in[0,1)^d$, expanding $\log[\phi(k+u)/\phi(k)]$ and integrating the resulting bounds on the density gives}
{\revisioncolor{}
\[
\left|\log\frac{q(k)}{\phi(k)}\right|\le \sqrt d\,\|Ak\|_2+\tfrac d2\|A\|_{\mathrm{op}}.
\]}
\rev{Since $X$ is centered and $\operatorname{Cov}(X)\preceq 2K_{\mathbb Z}$,
$\mathbb E\|AX\|_2^2\le 2\operatorname{tr}(A)$.
Almost isotropicity and~\eqref{eq:cell-cov} give
$\lambda_{\min}(K_{\mathbb Z})\ge \sigma^2/2$ eventually.
This implies that the expected logarithmic error is 
$O_d(\sigma^{-1})$, and hence}
\[
\begin{aligned}
D\!\left(X\middle\|Z^{(\mathbb Z^d)}\right)
&=
\frac d2\log(2\pi)+\frac12\log\det(K_{\mathbb Z})
+\frac12\operatorname{tr}
 \left(K_{\mathbb Z}^{-1}\operatorname{Cov}(X)\right)
-H(X)+O_d(\sigma^{-1}),
\end{aligned}
\]
\rev{with an analogous result for $Y$}. Thus, 
\begin{equation} \label{discreteDs}
D\!\left(X\middle\|Z^{(\mathbb Z^d)}\right)
+D\!\left(Y\middle\|Z^{(\mathbb Z^d)}\right)=
d\log(2\pi e)+\log\det (K_{\mathbb Z})
-H(X)-H(Y)+O_d(\sigma^{-1}).
\end{equation}

For the continuous relative entropies we have the standard expression
\begin{equation}\label{continuousDs}
D(\widehat X\|\rev{G})+D(\widehat Y\|\rev{G})
=
d\log(2\pi e)+\log\det( K)
-h(\tilde X)-h(\tilde Y).
\end{equation}
\rev{By~\eqref{eq:cell-cov},}
\[
\|K_{\tilde X}-\operatorname{Cov}(X)\|_{\mathrm{op}}
=O_d(\sigma_X)
\]
and similarly for $Y$. Hence,
\[
\|K-K_{\mathbb Z}\|_{\mathrm{op}}
=O_d(\sigma_X+\sigma_Y).
\]
Moreover, almost isotropicity and the same estimates imply
that
\[
\lambda_{\min}(K_{\mathbb Z})
= \Theta_d( \sigma_X^2+\sigma_Y^2).
\]
Consequently,
\[
\left\|
K_{\mathbb Z}^{-1/2}(K-K_{\mathbb Z})K_{\mathbb Z}^{-1/2}
\right\|_{\mathrm{op}}
=
O_d\!\left(
\frac{\sigma_X+\sigma_Y}{\sigma_X^2+\sigma_Y^2}
\right),
\]
and, therefore,
\[
\begin{aligned}
\log\det (K)-\log\det (K_{\mathbb Z})
&=
\log\det\!\left(
I_d+K_{\mathbb Z}^{-1/2}(K-K_{\mathbb Z})
K_{\mathbb Z}^{-1/2}
\right)\\
&=
O_d\left(
\frac{\sigma_X+\sigma_Y}{\sigma_X^2+\sigma_Y^2}
\right)
=O_d(\sigma^{-1}),
\end{aligned}
\]
where $\sigma=\min\{\sigma_X,\sigma_Y\}$.
Substituting this in~\eqref{continuousDs} and using~\eqref{1entestimate}, 
we obtain 
\begin{equation} 
\label{Dsapprox}
   D(\widehat X\|\rev{G})+D(\widehat Y\|\rev{G})  
= D \left(X\middle\|Z^{(\mathbb Z^d)}\right)
+D\!\left(Y\middle\|Z^{(\mathbb Z^d)}\right)+ O_d(\log \sigma/\sigma).
\end{equation}

Since
$\min\{\lambda_{\min}(K_{\tilde X}),
       \lambda_{\min}(K_{\tilde Y})\}
\le\lambda_{\min}(K)\le\lambda_{\max}(K)$,
the stability coefficient on the right-hand side 
of~\eqref{eldanmikineq} is uniformly bounded above. \rev{Substituting~\eqref{LHSapprox} on the left of~\eqref{eldanmikineq}
and~\eqref{Dsapprox} on its right gives~\eqref{lambdasconcl}.}

\rev{Finally, by almost isotropicity and~\eqref{eq:cell-cov}, eventually
$\tfrac12\sigma_X^2 I_d\preceq K_{\tilde X}\preceq 2\sigma_X^2 I_d$
and likewise for $Y$. Writing $T=\sigma_X^2+\sigma_Y^2$, we thus have
$TI_d/4\preceq K\preceq TI_d$. The factor cubed in~\eqref{lambdasconcl}
is at least $\sigma^2/(32T)$, which is at least
$[32(1+\max\{C_2^2,C_1^{-2}\})]^{-1}$
when $C_1\le\sigma_X/\sigma_Y\le C_2$.
Dividing by the resulting lower bound for the stability coefficient
yields~\eqref{discreteStabilityZd} and completes the proof.}
\end{proof}

\section*{Acknowledgments}
%%%%%%%%%%%%%%%%%%%%%%%%%%%%%%%%%%%%%%%%%%%%%%%%%%%%%%%%%%%%%%%%%%%%%%%%%

L.G. and I.K. were supported in part by the {\small EPSRC}-funded 
{\small INFORMED-AI} project EP/Y028732/1. L.G. was supported in part 
by a grant of access to OpenAI models through the ChatGPT for Academic 
Researchers program. 
ChatGPT-6 was used for assistance in exploring and checking 
proof strategies. The authors provided the mathematical ideas 
and directed the development of the arguments.
All results and proofs were written and independently 
verified by the authors, who take full responsibility 
for the content of the article.

\bibliographystyle{plain}
\bibliography{ik}

\end{document}